\documentclass[preprint,12pt]{elsarticle}
\usepackage{amsmath,amssymb,amsthm,bm}
\usepackage{graphicx}
\usepackage{booktabs,multirow}
\usepackage{adjustbox}
\usepackage[section]{placeins}
\usepackage{siunitx}
\usepackage{xcolor}
\usepackage[ruled,vlined,linesnumbered]{algorithm2e}
\usepackage[colorlinks=true,linkcolor=blue!60!black,citecolor=blue!60!black,urlcolor=blue!60!black]{hyperref}
\usepackage[capitalise,nameinlink]{cleveref}
\usepackage{lineno}

\journal{Comput. Methods Appl. Mech. Engrg.}

\newtheorem{proposition}{Proposition}
\newtheorem{remark}{Remark}
\newcommand{\bx}{\bm{x}}
\newcommand{\bX}{\bm{X}}
\newcommand{\bd}{\bm{d}}
\newcommand{\bD}{\bm{D}}
\newcommand{\ba}{\bm{a}}
\newcommand{\bA}{\bm{A}}
\newcommand{\be}{\bm{e}}
\newcommand{\bE}{\bm{E}}
\newcommand{\bff}{\bm{f}}
\newcommand{\bphi}{\bm{\varphi}}
\newcommand{\btheta}{\bm{\theta}}
\newcommand{\Sph}{\mathbb{S}^2}
\newcommand{\R}{\mathbb{R}}
\newcommand{\dd}{\,\mathrm{d}}

\begin{document}

\begin{frontmatter}

\title{A vertex--edge energy formulation of geometrically exact quadrilateral shells: equivalence to director-based MITC4 elements, automatic differentiation, and verification by manufactured solutions}

\author[ismd]{Michael A. Kraus\corref{cor1}}
\ead{kraus@ismd.tu-darmstadt.de}
\author[mech]{Dominik Schillinger}
\author[kaust]{Dominik L. Michels}
\cortext[cor1]{Corresponding author}
\affiliation[ismd]{organization={Institute of Structural Mechanics and Design (ISM+D), Technical University of Darmstadt},
            city={Darmstadt}, country={Germany}}
\affiliation[mech]{organization={Institute for Mechanics, Computational Mechanics Group, Technical University of Darmstadt},
            city={Darmstadt}, country={Germany}}
\affiliation[kaust]{organization={Intelligent Algorithms in Modeling and Simulation Group, Department of Computer Science, Technical University of Darmstadt},
            city={Darmstadt}, country={Germany}}

\begin{abstract}
We show that a geometrically exact, director-based four-node shell with MITC transverse shear interpolation can be written exactly as a sum of local vertex--edge stencils: corner metrics of incident edges, director differences along edges, and transverse shear strains defined on edges. With vertex quadrature the identity is exact; with $2\times2$ Gauss quadrature it is the director-based MITC4 element. The contribution is not a new shell theory but an energy representation from which all discrete quantities follow consistently; it also shows that edge-and-diagonal length energies fail the patch test on general quadrilaterals. We assess what this enables and at what cost. Residual, tangent and geometric stiffness follow from one face energy by automatic differentiation, whose time and memory we measure up to $3.3\times10^5$ degrees of freedom; face-wise Hessian--vector products give a verified matrix-free operator whose efficiency hinges on a thickness-robust preconditioner. Manufactured solutions with automatically differentiated loads, and tested rules for stable nonlinear manufactured states, yield optimal observed rates on regular and smoothly distorted meshes, no shear locking up to a slenderness of $10^4$, and the reduced director accuracy on randomly distorted meshes predicted for the MITC shear space. The same energy drives implicit dynamics with incremental potential contact. A consistent triangle on identical vertices converges to the same solutions but is stiffer at panel scale.
\end{abstract}


\end{frontmatter}

\section{Introduction}
\label{sec:intro}
Four-node shell elements with assumed natural transverse shear strains (MITC4) \cite{DvorkinBathe1984,BatheDvorkin1985} have been a workhorse of shell analysis for four decades, and their geometrically exact, stress-resultant counterparts with an inextensible director \cite{SimoFox1989,SimoFoxRifai1990,BuechterRamm1992} are equally established. Since their introduction, the field has addressed the locking phenomena of low-order shells along several lines \cite{ChapelleBathe1998,ChapelleBathe2011,Bischoff2017}: higher-order MITC elements \cite{BucalemBathe1993} and remedies for membrane locking \cite{Pitkaranta1992,KoLeeBathe2017,NeunteufelSchoeberl2021}; enhanced assumed strains \cite{SimoRifai1990,BuechterRammRoehl1994}; the discrete strain gap method, which treats triangles and quadrilaterals in one framework \cite{Bletzinger2000}; and solid-shell formulations with only displacement degrees of freedom \cite{HauptmannSchweizerhof1998,Klinkel2006}. Isogeometric analysis \cite{Hughes2005} brought smooth shell discretisations of Kirchhoff--Love \cite{Kiendl2009} and Reissner--Mindlin type \cite{Benson2010,Dornisch2013}, with its own locking analysis and remedies \cite{Echter2013,Oesterle2016,Bouclier2013}, variationally consistent treatment of trimmed geometries at finite deformations \cite{Guo2018}, and mixed formulations with robust time integration for nonlinear shell dynamics \cite{GebhardtRolfes2017}. The behaviour of all these formulations on standard benchmarks \cite{MacNealHarder1985,Belytschko1985,Sze2004} is thoroughly documented.

In parallel, discrete differential geometry and visual computing formulate thin shells as energies of mesh quantities such as hinge angles and discrete fundamental forms \cite{Grinspun2003,Chen2018,Weischedel2012}, almost exclusively on triangle meshes, and combine them with variational time integration and intersection-free contact \cite{Li2020IPC,Li2021CIPC}. Quadrilateral nets, which are the natural output of architectural panelisation \cite{Pottmann2007,Liu2006} and of tensor-product design, have only recently returned to this second tradition \cite{Ni2024}.

This paper connects the two traditions through a single observation. A geometrically exact, director-based MITC4 discretisation can be written \emph{exactly} as a sum of local vertex--edge stencils: corner metrics built from the two incident edges, director differences along edges, and transverse shear strains defined on edges (\cref{prop:equiv}). With vertex quadrature the identity is exact; with $2\times2$ Gauss quadrature one recovers the familiar director-based MITC4 element. We do not claim a new element or a new shell theory; the contribution lies in the energy representation, from which residual, tangent, geometric stiffness and the input of incremental-potential dynamics and contact follow consistently. Nor is automatic differentiation of an energy functional new in finite element analysis: it underlies code generation tools \cite{KorelcWriggers2016} and recent energy-centric differentiable frameworks such as JAX-FEM \cite{Xue2023} and tatva \cite{Pundir2026}, which obtain residuals, sparse tangents (via coloured Hessian--vector products) and matrix-free operators from a global energy and add contact as an energy term. We use the equivalence as the starting point and ask what this local energy representation makes possible, and at what cost:
\begin{enumerate}
\item \emph{Consistency by construction.} The representation shows which discrete-geometry energies on quad meshes are consistent and which are not. Energies that penalise changes of edge and diagonal lengths, a natural transfer of triangle-based discrete shells, fail the patch test on general quadrilaterals (\cref{rem:ed}).
\item \emph{Derivatives from one scalar function.} Residual, consistent tangent and the directional derivative of the tangent (geometric stiffness) follow from the face energy by automatic differentiation (AD), without separate hand derivations. We measure the cost and memory of each phase separately and show where AD is cheap and where it is not (\cref{sec:ad}).
\item \emph{Operator products without a matrix.} Because the energy is a sum of face stencils, Hessian--vector products are available element by element. We demonstrate a matrix-free Krylov solver on a standard benchmark and quantify its cost against the assembled tangent (\cref{sec:matfree}).
\item \emph{Verification of a geometrically nonlinear shell by manufactured solutions.} AD of the continuous Euler--Lagrange operator generates body loads and boundary data for arbitrary deformation--director fields. Stability of nonlinear manufactured states turns out to be the central difficulty, and we give and test design rules for it (\cref{sec:mms,sec:verif}).
\item \emph{One energy for contact and dynamics.} The same scalar energy enters the incremental potential of implicit dynamics with Incremental Potential Contact (IPC) and friction, and a separate transverse shear modulus spans shear-soft shells and the Kirchhoff--Love limit (\cref{sec:shearcontact}).
\end{enumerate}
Since the discretisation coincides with a director-based MITC4 element, its accuracy on standard problems is expected; \cref{sec:bench} confirms it. The comparison with triangles on identical vertex sets (\cref{sec:quadtri}) uses a consistent Cosserat P1 triangle with MITC3-type shear (TS) as the reference. Discrete shells (DS) \cite{Grinspun2003} are included as the standard baseline of visual computing only; they do not represent triangle elements in general.

\Cref{tab:position} positions the formulation. It differs from MITC4 not in its approximation spaces but in how it is written, implemented and verified. It differs from the bicubic Hermite quadrilaterals of Ni et al.\ \cite{Ni2024}, which use 12 dofs per node and $C^1$ continuity on structured patches, by admitting unstructured meshes and transverse shear at 5 dofs per vertex.

\begin{table}[t]
\centering\small
\caption{Positioning of the present formulation.}
\label{tab:position}
\begin{adjustbox}{max width=\textwidth}
\begin{tabular}{lllll}
\toprule
 & dofs/vertex & mesh & transverse shear & derivatives, verification, contact\\
\midrule
MITC4, director-based \cite{DvorkinBathe1984,SimoFoxRifai1990} & 5--6 & unstructured quads & yes (edge tying) & usually hand-derived $\bm B$ matrices; benchmarks; separate contact algorithms\\
Discrete shells \cite{Grinspun2003} & 3 & triangles & no & energy-based, AD or hand; qualitative; IPC \cite{Li2021CIPC}\\
BHEM \cite{Ni2024} & 12 & structured quad patches & no & energy-based; benchmarks; point sampling with impulses\\
present (QS-C, QS-G) & 5 & unstructured quads, & yes, incl.\ & AD of one face energy; MMS + benchmarks;\\
 & & extraordinary vertices & Kirchhoff limit & IPC with friction (intersection-free)\\
\bottomrule
\end{tabular}
\end{adjustbox}
\end{table}

The paper is organised as follows. \Cref{sec:continuum} summarises the continuous model, \cref{sec:discrete} gives the vertex--edge energy and the equivalence, and \cref{sec:ad} treats automatic differentiation, its cost and the matrix-free operator. \Cref{sec:mms,sec:verif} contain the manufactured-solution methodology and the verification, \cref{sec:bench} the benchmarks, \cref{sec:shearcontact} shear-soft shells, dynamics and contact, and \cref{sec:quadtri} the comparison with triangles. \Cref{sec:discussion} discusses benefits, costs and limitations of the representation, and \cref{sec:conclusion} concludes.

\section{Continuous model}
\label{sec:continuum}
Let $\Omega\subset\R^2$ be a parameter domain with coordinates $s=(s^1,s^2)$ and $\bX:\Omega\to\R^3$ the reference mid-surface, with base vectors $\bA_\alpha=\bX_{,\alpha}$, metric $A_{\alpha\beta}=\bA_\alpha\cdot\bA_\beta$, inverse metric $A^{\alpha\beta}$, $A=\det[A_{\alpha\beta}]$, and unit reference director $\bD=\bA_1\times\bA_2/\|\bA_1\times\bA_2\|$. The deformed shell of thickness $t$ is described by the mid-surface map $\bphi:\Omega\to\R^3$ and a unit director field $\bd:\Omega\to\Sph$ (five-parameter Cosserat/Naghdi model with inextensible director \cite{SimoFox1989,Weischedel2012}). With $\ba_\alpha=\bphi_{,\alpha}$ the membrane, bending and transverse shear strains are
\begin{align}
\varepsilon_{\alpha\beta} &= \tfrac12\left(\ba_\alpha\cdot\ba_\beta - \bA_\alpha\cdot\bA_\beta\right),\label{eq:eps}\\
\kappa_{\alpha\beta} &= \tfrac12\left(\ba_\alpha\cdot\bd_{,\beta}+\ba_\beta\cdot\bd_{,\alpha}\right) - \tfrac12\left(\bA_\alpha\cdot\bD_{,\beta}+\bA_\beta\cdot\bD_{,\alpha}\right),\label{eq:kap}\\
\gamma_\alpha &= \ba_\alpha\cdot\bd - \bA_\alpha\cdot\bD.\label{eq:gam}
\end{align}
They are invariant under superposed rigid motions. For $\bd$ equal to the deformed normal the shear strain vanishes and the model reduces to the Kirchhoff--Love limit. With the Saint-Venant--Kirchhoff (SVK) plane-stress norm
\begin{equation}
\|\bm{S}\|_H^2 := \frac{E}{1-\nu^2}\Big[\nu\,\big(A^{\alpha\beta}S_{\alpha\beta}\big)^2+(1-\nu)\,A^{\alpha\gamma}A^{\beta\delta}S_{\alpha\beta}S_{\gamma\delta}\Big],
\end{equation}
transverse shear modulus $G_t$ ($=G=E/(2(1+\nu))$ unless stated otherwise) and $k_s=5/6$, the energy density per unit reference area and the total potential for dead loads $\bff$ and director loads $\bm m$ (per unit parametric area) are
\begin{align}
W &= \frac{t}{2}\|\bm{\varepsilon}\|_H^2+\frac{t^3}{24}\|\bm{\kappa}\|_H^2+\frac{k_sG_tt}{2}A^{\alpha\beta}\gamma_\alpha\gamma_\beta,\label{eq:W}\\
\Pi(\bphi,\bd)&=\int_\Omega \overline{W}\dd s-\int_\Omega\big(\bff\cdot\bphi+\bm{m}\cdot\bd\big)\dd s,\qquad \overline{W}=\sqrt{A}\,W.\label{eq:Pi}
\end{align}
Stationarity with respect to $\bphi$ and to variations $\delta\bd\perp\bd$ gives the Euler--Lagrange equations
\begin{align}
-\partial_\alpha\Big(\frac{\partial\overline{W}}{\partial\ba_\alpha}\Big) &= \bff,\label{eq:ELphi}\\
\bm{P}_{\bd}\Big[\frac{\partial\overline{W}}{\partial\bd}-\partial_\alpha\Big(\frac{\partial\overline{W}}{\partial\bd_{,\alpha}}\Big)-\bm{m}\Big]&=\bm{0},\qquad \bm{P}_{\bd}=\bm{I}-\bd\otimes\bd.\label{eq:ELd}
\end{align}
Only the tangential part of the director equation is constrained; the normal component of $\bm{m}$ is balanced by the reaction of the constraint $\|\bd\|=1$ and does no work (\cref{sec:stability}).

\section{Vertex--edge formulation and equivalence to MITC4}
\label{sec:discrete}
\subsection{Mesh data}
Let $\mathcal{M}=(V,E,F)$ be a quadrilateral mesh with reference vertex positions $\bX_I$ and unit reference directors $\bD_I$. The deformed state is described by $\bx_I\in\R^3$ and $\bd_I\in\Sph$, i.e.\ five degrees of freedom per vertex. For a face with counter-clockwise vertices $1,2,3,4$ we write $\be_{ij}=\bx_j-\bx_i$ for edges and $\bm{g}_1=\bx_3-\bx_1$, $\bm{g}_2=\bx_4-\bx_2$ for diagonals; capital letters denote reference quantities.

\subsection{Vertex--edge energy}
\begin{figure}[t]
\centering
\includegraphics[width=0.5\textwidth]{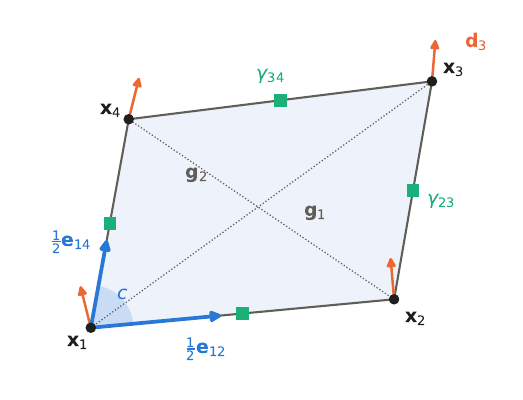}
\caption{Quantities of the vertex--edge energy on one face: the corner $c$ at vertex 1 with its two incident half-edges (blue), unit directors (orange), edge midpoints at which the transverse shear is tied (green), and the diagonals $\bm g_1,\bm g_2$, which do \emph{not} enter the consistent energy (\cref{rem:ed}).}
\label{fig:schematic}
\end{figure}
At the corner $c$ of a face at vertex $i$ (\cref{fig:schematic}) with incident edges to $j$ and $k$ (counter-clockwise), define
\begin{equation}
\ba^c_1=\tfrac12\be_{ij},\quad \ba^c_2=\tfrac12\be_{ik},\qquad \bd^c_{,1}=\tfrac12(\bd_j-\bd_i),\quad \bd^c_{,2}=\tfrac12(\bd_k-\bd_i),
\end{equation}
and the analogous reference quantities. The corner membrane and bending strains are \cref{eq:eps,eq:kap} evaluated with these quantities: the corner metric is the Gram matrix of the two incident edges, and the corner curvature consists of the projections of the director differences along the edges onto the edges. The transverse shear strain is defined \emph{on edges},
\begin{equation}
\gamma_{ij}=\tfrac14\,\be_{ij}\cdot(\bd_i+\bd_j)-\tfrac14\,\bE_{ij}\cdot(\bD_i+\bD_j),
\label{eq:edgeshear}
\end{equation}
and the corner shear vector is $\bm\gamma^c=(\gamma_{ij},\gamma_{ik})$. The discrete energy is a weighted sum over corners,
\begin{equation}
\Pi_h^{\mathrm{C}}=\sum_{f\in F}\sum_{c\in f} w_c\,W\big(\bm\varepsilon^c,\bm\kappa^c,\bm\gamma^c;\bA^c\big),\qquad w_c=\sqrt{\det[\bA^c_\alpha\cdot\bA^c_\beta]}=\tfrac14\|\bE_{ij}\times\bE_{ik}\|,
\label{eq:PiC}
\end{equation}
minus the work of external loads. Each corner term depends only on a vertex and its two neighbours within the face, and all terms are scalar products of edges and directors, so the energy is objective by construction.

\begin{proposition}[Equivalence]
\label{prop:equiv}
Let $\bx^h,\bd^h$ be the bilinear interpolants of the vertex values on the reference square $[-1,1]^2$ of each face. Then \cref{eq:PiC} equals the energy \cref{eq:Pi} of $(\bx^h,\bd^h)$ evaluated with (a) the four-point vertex (Lobatto) rule for the membrane and bending terms and (b) the transverse shear strain interpolated from the covariant components tied at the edge midpoints,
\begin{equation}
\begin{aligned}
\gamma_\xi(\xi,\eta)&=\tfrac{1-\eta}{2}\,\gamma_\xi(0,-1)+\tfrac{1+\eta}{2}\,\gamma_\xi(0,1),\\
\gamma_\eta(\xi,\eta)&=\tfrac{1-\xi}{2}\,\gamma_\eta(-1,0)+\tfrac{1+\xi}{2}\,\gamma_\eta(1,0).
\end{aligned}
\label{eq:tying}
\end{equation}
\end{proposition}
\begin{proof}
At the vertex $(\xi,\eta)=(-1,-1)$ the bilinear map gives $\bx^h_{,\xi}=\tfrac12(\bx_2-\bx_1)$, $\bx^h_{,\eta}=\tfrac12(\bx_4-\bx_1)$ and likewise for $\bd^h$, which are the corner quantities above; the other vertices follow by symmetry, with the orientation of the edge pair absorbed by the symmetric strain definitions and the absolute value of the corner weight. At the edge midpoint $(0,-1)$, $\bx^h_{,\xi}=\tfrac12\be_{12}$ and $\bd^h=\tfrac12(\bd_1+\bd_2)$, so $\gamma_\xi(0,-1)$ is \cref{eq:edgeshear}. At $(-1,-1)$ the tying interpolation \cref{eq:tying} returns exactly the two incident-edge values. The vertex rule has unit weights on $[-1,1]^2$, and the area element at a vertex is $w_c$.
\end{proof}

\paragraph{Gauss variant and naming}
Replacing the vertex rule by the $2\times2$ Gauss rule for the membrane and bending terms while keeping the edge shear gives the geometrically exact, director-based MITC4 element of stress-resultant type \cite{SimoFoxRifai1990}. We denote the vertex variant by \emph{QS-C} and the Gauss variant by \emph{QS-G}. Variants with pointwise (``full'') shear carry the suffix \emph{-F} and serve only to demonstrate locking. \Cref{tab:mitc4} lists what the two variants share with MITC4 and where they differ.

\begin{table}[t]
\centering\small
\caption{QS-C and QS-G compared with a director-based MITC4 element. ``Identical'' means identical discrete energy for identical vertex data.}
\label{tab:mitc4}
\begin{adjustbox}{max width=\textwidth}
\begin{tabular}{lll}
\toprule
Aspect & QS-G & QS-C\\
\midrule
interpolation of $\bx$, $\bd$ & bilinear (identical) & bilinear (identical)\\
transverse shear & MITC4 edge tying (identical) & MITC4 edge tying (identical)\\
membrane and bending quadrature & $2\times2$ Gauss (identical) & 4-point vertex rule (differs)\\
written as & Gauss-point energy & sum of three-vertex corner stencils, \cref{eq:PiC}\\
director parametrisation & exponential map, chart rebasing & exponential map, chart rebasing\\
residual, tangent, geometric stiffness & AD of the face energy & AD of the face energy\\
expected accuracy & that of MITC4 & MITC4 with more membrane locking on coarse curved meshes\\
\bottomrule
\end{tabular}
\end{adjustbox}
\end{table}

\Cref{prop:equiv} has two consequences that are used throughout. First, consistency of $\Pi^{\mathrm C}_h$ follows from that of the bilinear interpolation: the vertex rule integrates constants and bilinear functions exactly, and the bilinear space reproduces linear fields on arbitrary quadrilaterals, so rigid motions and constant-strain states are represented exactly (\cref{sec:basic}). Second, the edge shear \cref{eq:edgeshear} is the MITC tying of Dvorkin and Bathe \cite{DvorkinBathe1984,BatheDvorkin1985}. Its discrete shear space is the rotated lowest-order Raviart--Thomas space mapped by the bilinear map. This explains both the absence of shear locking and the reduced director accuracy on meshes that are not asymptotically parallelogram (\cref{sec:meshquality}).

\begin{remark}[Edge-and-diagonal strains]
\label{rem:ed}
For a bilinear quad, the in-plane shear strain at the face centre is $\varepsilon_{\xi\eta}(0,0)=\tfrac1{32}\big(\|\bm{g}_1\|^2-\|\bm{g}_2\|^2-\|\bm{G}_1\|^2+\|\bm{G}_2\|^2\big)$, and the normal strains at edge midpoints are $\tfrac18(\|\be_{ij}\|^2-\|\bE_{ij}\|^2)$; the bending strains have the same structure with director differences along edges and diagonals. An energy built from changes of edge and diagonal lengths is therefore equivalent to tying the covariant membrane and bending strains at the edge midpoints and the face centre. This is exact for constant strain on parallelograms. On general quadrilaterals the covariant components of a constant strain field vary over the face and the tied field does not reproduce them. We implemented this variant in the same code. It passes the rank test but fails the membrane patch test with a relative nodal error of 50\,\% and the bending patch test with 45\,\% on the distorted five-element patch. Energies of this type are therefore not consistent on general quad meshes, which is why we build on \cref{prop:equiv}.
\end{remark}

\subsection{Director parametrisation}
Directors are parametrised by the exponential map of the sphere around a chart base $\bm{C}_I\in\Sph$,
\begin{equation}
\bd_I=\exp_{\bm{C}_I}(\bm{T}_I\btheta_I)=\cos\|\bm{v}\|\,\bm{C}_I+\frac{\sin\|\bm{v}\|}{\|\bm{v}\|}\bm{v},\qquad \bm{v}=\bm{T}_I\btheta_I,\ \btheta_I\in\R^2,
\label{eq:exp}
\end{equation}
with $\bm{T}_I\in\R^{3\times2}$ an orthonormal basis of the tangent plane at $\bm{C}_I$ and initially $\bm{C}_I=\bD_I$. Because \cref{eq:exp} is a diffeomorphism only for $\|\btheta_I\|<\pi$, the chart is \emph{rebased} after each converged load step ($\bm{C}_I\leftarrow\bd_I$, $\btheta_I\leftarrow\bm{0}$). Rotations are then unbounded (\cref{sec:cantilevers}). Strains are measured relative to the fixed reference $(\bX_I,\bD_I)$, so rebasing does not change the energy. Symmetry conditions $\bd\cdot\bm{n}_{\mathrm{sym}}=0$ are imposed by aligning the first column of $\bm{T}_I$ with $\bm{n}_{\mathrm{sym}}$ and fixing $\theta_{I,1}$. The functions $\cos\sqrt{z}$ and $\sin\sqrt{z}/\sqrt{z}$ are evaluated through their Taylor series for small $z=\|\bm{v}\|^2$, so that derivatives of all orders are exact at $\btheta=\bm{0}$.

\section{Automatic differentiation: cost, memory and a matrix-free operator}
\label{sec:ad}
\label{sec:solution}
\subsection{Derivatives of the face energy}
The only element-level routine is the scalar face energy $\Pi_f(\bm{q}_f)$ with $\bm{q}_f\in\R^{20}$ (displacements $\bm{u}_I=\bx_I-\bX_I$ and angles $\btheta_I$ of four vertices), implemented in JAX \cite{JAX2018}. Residual, tangent and Hessian--vector product,
\begin{equation}
\bm{r}_f=\nabla\Pi_f,\qquad \bm{K}_f=\nabla^2\Pi_f,\qquad \bm{K}_f\bm v_f=\tfrac{\mathrm d}{\mathrm d\epsilon}\nabla\Pi_f(\bm q_f+\epsilon\bm v_f)\big|_{\epsilon=0},
\end{equation}
{\sloppy are obtained by reverse-mode AD (\texttt{jax.grad}), forward-over-reverse AD (\texttt{jax.hessian}) and a forward-mode derivative of the gradient (\texttt{jax.jvp}), vectorised over all faces (\texttt{jax.vmap}) and compiled with XLA. The tangent is thus consistent with the energy, including all geometric terms and the curvature of the director manifold, without a hand-derived $\bm B$ matrix or geometric stiffness. External director loads $-\bm{m}_I\cdot\bd_I$ and conservative end moments about a fixed axis (potential $-M\psi(\bd_I)$ with $\psi$ the planar rotation angle, accumulated across chart rebasings) are nodal energies and are differentiated in the same way. The directional derivative of the tangent,\par}
\begin{equation}
\bm{K}'[\Delta\bm{q}]=\frac{\mathrm d}{\mathrm d\epsilon}\nabla^2\Pi(\bm{q}+\epsilon\Delta\bm{q})\Big|_{\epsilon=0},
\end{equation}
is the forward-mode derivative of the Hessian and provides the exact geometric stiffness for linearised buckling (\cref{sec:buckling,sec:roof}). AD therefore removes the derivation and the possible inconsistency between residual, tangent and geometric stiffness. It is neither free in computing time nor by itself evidence of novelty \cite{GriewankWalther2008,KorelcWriggers2016}; \cref{sec:adcost} quantifies its cost.

\subsection{Cost and memory by phase}
\label{sec:adcost}
\begin{figure}[t]
\centering
\includegraphics[width=\textwidth]{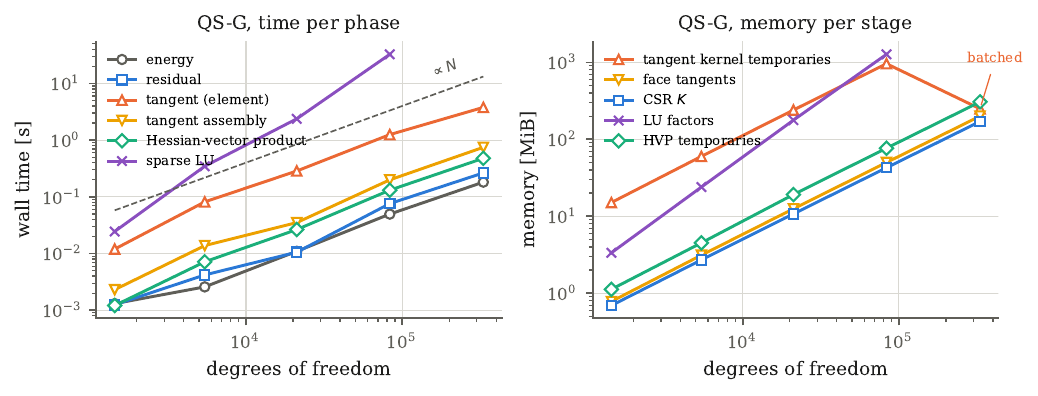}
\caption{Cost of the AD phases for QS-G versus the number of degrees of freedom. Left: wall time; right: memory.}
\label{fig:adcost}
\end{figure}

We separate the phases of one Newton step at a generic nonlinear state: the Scordelis--Lo geometry ($R=25$, \SI{40}{\degree}, $L/2=25$) with a smooth displacement of about $0.5$ and director rotations of about $0.3$\,rad, on $n\times n$ meshes with $n=16,\dots,256$. Each case runs in a fresh process on one workstation (Intel Xeon at 2.8\,GHz, 2 cores, 8\,GB, JAX~0.11.2 on the CPU, double precision); times are medians of repeated runs after compilation. Memory is reported per stage: XLA buffers from the compiled memory analysis, the element tangents, the CSR matrix, the LU factors (SuperLU with COLAMD ordering) and the peak resident set size. \Cref{tab:adtime,tab:admem,tab:adratio,fig:adcost} show the results for QS-G and the ratios for all three element types. The AD Hessian--vector product agrees with the product of the assembled tangent to $3\times10^{-16}$ (relative) in every case.

\begin{table}[t]
\centering\small
\caption{Wall time per phase for QS-G at a generic nonlinear state. Element kernels act on all faces at once; HVP: matrix-free Hessian--vector product including the scatter; compile: XLA compilation of the four kernels (once per mesh, independent of the number of Newton steps). The LU factorisation at $256^2$ was skipped: its factors grow by a factor of about $7$ per refinement, which extrapolates to about $9$\,GiB. At $256^2$ the tangent kernel is evaluated in batches of $4096$ faces.}
\label{tab:adtime}
\begin{adjustbox}{max width=\textwidth}\begin{tabular}{rrrrrrrrrrr}
\toprule
 & & \multicolumn{3}{c}{element kernels [ms]} & \multicolumn{2}{c}{assembly [ms]} & & \multicolumn{2}{c}{sparse LU [s]} & \\
\cmidrule(lr){3-5}\cmidrule(lr){6-7}\cmidrule(lr){9-10}
mesh & dofs & energy & residual & tangent & residual & tangent & HVP [ms] & factor & solve & compile [s]\\
\midrule
$16^2$ & 1445 & 1.3 & 1.2 & 12.0 & 0.01 & 2.3 & 1.2 & 0.02 & 0.001 & 10.0\\
$32^2$ & 5445 & 2.6 & 4.2 & 81.4 & 0.03 & 13.8 & 7.1 & 0.35 & 0.008 & 9.8\\
$64^2$ & 21125 & 11.0 & 10.6 & 285.4 & 0.19 & 35.1 & 26.5 & 2.37 & 0.030 & 9.6\\
$128^2$ & 83205 & 49.6 & 75.9 & 1250 & 1.77 & 199.1 & 131.0 & 32.55 & 0.258 & 10.6\\
$256^2$ & 330245 & 181.7 & 264.1 & 3775 & 6.65 & 746.7 & 478.3 & -- & -- & 9.7\\
\bottomrule
\end{tabular}\end{adjustbox}
\end{table}

\begin{table}[t]
\centering\small
\caption{Memory per stage for QS-G [MiB]. Temporaries: scratch buffers of the compiled XLA kernel; face tangents $\bm K_f$: output of the tangent kernel ($400$ doubles per face); peak RSS includes the JAX runtime baseline given in the last column.}
\label{tab:admem}
\begin{adjustbox}{max width=\textwidth}\begin{tabular}{rrrrrrrrr}
\toprule
 & & \multicolumn{2}{c}{XLA tangent kernel} & & & & & \\
\cmidrule(lr){3-4}
mesh & dofs & temporaries & face tangents $\bm K_f$ & CSR $\bm K$ & LU factors & HVP temporaries & peak RSS & JAX baseline\\
\midrule
$16^2$ & 1445 & 15.1 & 0.8 & 0.7 & 3.4 & 1.1 & 444 & 218\\
$32^2$ & 5445 & 60.0 & 3.1 & 2.7 & 24.0 & 4.5 & 478 & 219\\
$64^2$ & 21125 & 240 & 12.5 & 10.7 & 177 & 19.2 & 902 & 220\\
$128^2$ & 83205 & 961 & 50.0 & 42.7 & 1271 & 76.6 & 3231 & 218\\
$256^2$ & 330245 & 249 (batched) & 200 & 170 & -- & 306 & 1772 & 220\\
\bottomrule
\end{tabular}\end{adjustbox}
\end{table}

\begin{table}[t]
\centering\small
\caption{Cost ratios on the $128^2$ mesh (TS: two triangles per quadrilateral, $15$ dofs per element).}
\label{tab:adratio}
\begin{adjustbox}{max width=\textwidth}\begin{tabular}{lrrrrrr}
\toprule
Variant & residual/energy & tangent/energy & HVP/residual & assembly/tangent kernel & LU/tangent kernel & tangent temporaries per element [kB]\\
\midrule
QS-C & 1.5 & 24 & 1.8 & 0.18 & 23 & 60\\
QS-G & 1.5 & 25 & 1.7 & 0.16 & 26 & 60\\
TS & 2.9 & 50 & 1.6 & 0.27 & 16 & 15\\
\bottomrule
\end{tabular}\end{adjustbox}
\end{table}

\Cref{tab:adinterp} summarises the findings.
\begin{table}[t]
\centering\small
\caption{What the measurements show.}
\label{tab:adinterp}
\begin{adjustbox}{max width=\textwidth}
\begin{tabular}{p{0.2\textwidth}p{0.75\textwidth}}
\toprule
Phase & Observation\\
\midrule
residual & $1.5$ times the energy evaluation for QS (reverse mode, as expected from the cheap-gradient principle \cite{GriewankWalther2008}).\\
tangent & about $25$ energy evaluations for the $20\times20$ face Hessian of QS ($50$ for TS per triangle, relative to its cheaper energy). This is the dominant AD cost.\\
assembly & COO$\to$CSR conversion of the tangent costs $16$--$27\,\%$ of the tangent kernel; residual assembly is negligible.\\
linear solve & the sparse LU factorisation costs $26$ tangent evaluations on $128^2$ and grows superlinearly; with a direct solver the AD tangent is a minor part of a Newton step beyond a few thousand dofs.\\
compilation & about $10$\,s for the four kernels, independent of the mesh size and paid once per mesh.\\
memory & the vectorised tangent kernel needs about $60$\,kB of temporaries per QS face ($961$\,MiB at $128^2$), more than the element tangents and the CSR matrix together. Evaluating it in batches bounds this ($249$\,MiB at $128^2$ with batches of $4096$ faces, $17\,\%$ faster). The LU factors dominate the memory of the direct solver ($1.3$\,GiB at $128^2$).\\
HVP & $1.7$ residual evaluations per product, with $O(N)$ memory; no element or global matrix is formed.\\
coloured assembly & $45$ global HVPs ($9$ colours) give the same CSR matrix, $2.4$--$4.6$ times slower than face Hessians on this CPU, without face tangents in memory.\\
\bottomrule
\end{tabular}
\end{adjustbox}
\end{table}
We did not implement a hand-derived MITC4 element in the same framework, so the measurements do not compare AD with hand-coded derivatives; the energy evaluation serves as the unit of cost. With a direct solver the cost of a Newton step is dominated by the factorisation once the mesh is moderately large, and the memory footprint of the AD tangent can be bounded by batching.

\paragraph{Assembly by coloured Hessian--vector products}
Globally differentiated frameworks such as tatva \cite{Pundir2026} assemble the sparse tangent without face Hessians: columns whose vertices share no neighbouring face are structurally orthogonal, a greedy distance-2 colouring of the vertex graph groups them, and one global Hessian--vector product per colour and vertex dof recovers all their entries. On the quadrilateral grids used here the colouring needs $9$ colours, i.e.\ $45$ products, independently of the mesh size. \Cref{tab:adcolor} compares this strategy with the face-Hessian assembly for QS-G (both in JAX, the products evaluated in groups of five seeds). The two matrices agree to round-off. On this CPU the coloured assembly is $2.4$--$4.6$ times slower than face Hessians plus COO assembly ($3.5$--$4.4$ on the three finest meshes), because $45$ global products process every face $45$ times instead of forming one $20\times20$ Hessian per face. It never stores face tangents, and its scratch memory ($285$\,MiB at $128^2$ for five seeds per call) is below that of the unbatched face Hessians and can be reduced further by evaluating fewer seeds per call. The choice between the two is therefore one of hardware and memory, not of accuracy; the speed comparison may well reverse on a GPU, which we did not test.

\begin{table}[t]
\centering\small
\caption{Assembled tangent by coloured Hessian--vector products (distance-2 vertex colouring, five seeds per call) versus face Hessians with COO assembly (QS-G, same state as \cref{tab:adtime}; b.: batched). Difference: largest entry-wise difference relative to the largest entry (not computed at $256^2$).}
\label{tab:adcolor}
\begin{adjustbox}{max width=\textwidth}\begin{tabular}{rrrrrrrrc}
\toprule
 & & & \multicolumn{2}{c}{tangent incl.\ assembly [s]} & \multicolumn{2}{c}{XLA temporaries [MiB]} & & \\
\cmidrule(lr){4-5}\cmidrule(lr){6-7}
mesh & dofs & colours (HVPs) & coloured & face Hessians & coloured & face Hessians & peak RSS [MiB] & max.\ rel.\ difference\\
\midrule
$16^2$ & 1445 & 9 (45) & 0.07 & 0.01 & 4.5 & 15.1 & 437 & $2.7\mathrm{e}{-15}$\\
$32^2$ & 5445 & 9 (45) & 0.23 & 0.10 & 17.9 & 60.0 & 532 & $4.9\mathrm{e}{-15}$\\
$64^2$ & 21125 & 9 (45) & 1.13 & 0.32 & 71.4 & 240 & 747 & $3.4\mathrm{e}{-16}$\\
$128^2$ & 83205 & 9 (45) & 5.44 & 1.45 & 285 & 961 & 1745 & $4.5\mathrm{e}{-16}$\\
$256^2$ & 330245 & 9 (45) & 19.68 & 4.52 & 1142 & 249 (b.) & 2921 & --\\
\bottomrule
\end{tabular}\end{adjustbox}
\end{table}

\subsection{Matrix-free tangent operator}
\label{sec:matfree}
The product $\bm v\mapsto\bm K\bm v$ is evaluated face by face as the AD Hessian--vector product of the face energies followed by a scatter; neither face tangents nor a global matrix is formed. We use it inside the conjugate gradient (CG) method for the linear Scordelis--Lo roof (QS-G, quarter model, relative residual $10^{-8}$) and compare it with the assembled CSR tangent, in the spirit of cell-based operator evaluation \cite{KronbichlerKormann2012}. Three preconditioners are used: Jacobi and nodal $5\times5$ block Jacobi, both computed face by face from $20$ Hessian--vector products per face without a global matrix, and smoothed-aggregation algebraic multigrid (AMG) \cite{Vanek1996,PyAMG2023} with the six rigid-body modes, expressed in the unknowns $(\bm u,\btheta)$, as near-null space. AMG is built from the assembled matrix and serves as a reference for what a strong preconditioner achieves. \Cref{tab:mf} gives the results; all iterative solutions agree with the direct solution to a relative deflection error below $3\times10^{-10}$.

\begin{table}[t]
\centering\small
\caption{Linear Scordelis--Lo roof (QS-G): cost of one operator application, sparse LU (factorisation and solve, assembled tangent), and CG iterations with wall times for assembled (asm.) and matrix-free (m.-f.) operators. AMG setup times ($0.02$--$1.3$\,s) are not included. $^\ddagger$The first solve took $26.6$\,s owing to a one-off warm-up; the median of two repeated solves is given. $^\ast$Iterates identical to the assembled block-Jacobi run (verified on the three coarser meshes); time estimated from the measured operator cost.}
\label{tab:mf}
\begin{adjustbox}{max width=\textwidth}\begin{tabular}{rrrrrrrrrr}
\toprule
 & & \multicolumn{2}{c}{operator application [ms]} & direct & \multicolumn{5}{c}{CG iterations (time [s])}\\
\cmidrule(lr){3-4}\cmidrule(lr){6-10}
mesh & dofs & CSR & matrix-free & LU [s] & asm.\ Jacobi & asm.\ block & m.-f.\ block & asm.\ AMG & m.-f.\ AMG\\
\midrule
$16^2$ & 1344 & 0.09 & 3.4 & 0.02 & 1248 (0.2) & 1114 (0.2) & 1110 (3.4) & 59 (0.1) & 59 (0.3)\\
$32^2$ & 5248 & 0.26 & 6.6 & 0.25 & 2493 (1.1) & 2102 (1.2) & 2101 (16.4) & 45 (0.5) & 45 (0.5)\\
$64^2$ & 20736 & 1.12 & 27.7 & 2.33 & 5030 (9.0) & 4113 (11.6) & 4112 (126.6) & 22$^\ddagger$ (0.5) & 22 (1.3)\\
$128^2$ & 82432 & 7.04 & 171.7 & 33.92 & 10291 (84.3) & 8267 (71.5) & 8267$^\ast$ (1490.8) & 67 (6.1) & 67 (13.7)\\
\bottomrule
\end{tabular}\end{adjustbox}
\end{table}

\begin{table}[t]
\centering\small
\caption{Geometrically nonlinear Scordelis--Lo roof (four times the standard load in four increments, QS-G, $32\times32$): Newton's method with three linear solvers (inexact Newton with forcing term $\eta_k=\min(10^{-2},\|\bm r_k\|/\|\bm r_0\|)$ \cite{EisenstatWalker1996} for CG). Wall times include compilation.}
\label{tab:mfnewton}
\begin{adjustbox}{max width=\textwidth}\begin{tabular}{lrrrrr}
\toprule
Linear solver & Newton its per load step & CG its (total) & HVP applications & wall [s] & $w_A$\\
\midrule
sparse LU, tangent assembled every iteration & 6, 5, 5, 5 & -- & -- & 14.1 & 0.7282\\
matrix-free CG, block Jacobi & 7, 6, 6, 6 & 29312 & 29312 & 242.8 & 0.7282\\
matrix-free CG, AMG of the reference tangent & 6, 6, 6, 5 & 429 & 429 & 15.8 & 0.7282\\
\bottomrule
\end{tabular}\end{adjustbox}
\end{table}

\begin{itemize}
\item \textbf{Cost per product.} One matrix-free product costs $24$--$36$ CSR products on this CPU, or $1.7$ residual evaluations (\cref{tab:adratio}). In exchange, the CSR matrix and the face tangents are never stored; the operator needs $O(N)$ memory ($77$\,MiB of temporaries at $128^2$ against $50+43$\,MiB for face tangents and CSR matrix plus $961$\,MiB of unbatched tangent temporaries, \cref{tab:admem}).
\item \textbf{Iteration counts.} With (block) Jacobi preconditioning the CG iterations roughly double with every refinement ($1114\to8267$), as expected for the ill-conditioned thin-shell operator in which bending stiffness scales with $t^3$ and membrane stiffness with $t$. Matrix-free CG is then far slower than sparse LU (an estimated $25$\,min against $34$\,s at $128^2$). With AMG and rigid-body near-null space the counts stay between $22$ and $67$, and matrix-free CG on $128^2$ needs $13.7$\,s against $33.9$\,s for the LU factorisation and solve.
\item \textbf{Nonlinear problems.} In an inexact Newton--Krylov method (\cref{tab:mfnewton}), the matrix-free operator reproduces the Newton iterates of the direct solver to within one iteration per load step and the same converged deflection. An AMG hierarchy built once from the reference tangent and reused at all later states keeps the total number of CG iterations at $429$ for $23$ Newton iterations; block Jacobi needs $29\,312$.
\end{itemize}
The matrix-free operator is thus available at no additional implementation effort and is verified, but it pays off only together with a preconditioner that is robust in the thickness. In this prototype the robust preconditioner still requires an assembled matrix, at least once. Matrix-free multigrid for thin shells is the natural next step and is not addressed here.

\subsection{What element-level AD does not provide}
The face energy is a differentiable function of the vertex data, the reference geometry and the material parameters, so element-level sensitivities with respect to any of them are available in the same way. Sensitivities of a \emph{complete} simulation, such as the derivative of an equilibrium displacement or of a buckling load with respect to the thickness distribution, are a different task: they require implicit differentiation of the equilibrium equations or an adjoint method, with solves involving the transposed tangent, and for dynamics with contact the differentiation of a time-stepping scheme with non-smooth events. We do not address these here; they are the subject of follow-up work.

\subsection{Nonlinear solver}
Equilibria are computed by Newton's method on the free degrees of freedom with an Armijo backtracking line search on $\Pi$; a trial step is also accepted if it halves the residual norm. If the Newton direction is not a descent direction, a Levenberg shift is added to the tangent, and director increments are capped at \SI{0.3}{rad} per iteration. Loads are applied incrementally with a consistent tangent predictor, $\Delta\bm{q}_{\mathrm{f}}=-\bm{K}_{\mathrm{ff}}^{-1}\big(\bm{r}_{\mathrm{f}}(\bm{q};\lambda_{n+1})+\bm{K}_{\mathrm{fc}}\Delta\bm{q}_{\mathrm{c}}\big)$ (f: free, c: prescribed dofs), and steps are bisected on failure. Convergence is declared when the residual norm falls below $10^{-10}$ times the norm of the external load vector or of the initial residual. For very thin shells the attainable residual is limited by the conditioning of the tangent, so an iteration is also accepted when the residual has dropped by six orders of magnitude and stagnates over two iterations after quadratic convergence. This acceptance is disabled for $L/t=10^4$ in \cref{sec:locking}, where it is unsafe.

\section{Manufactured solutions for geometrically nonlinear shells}
\label{sec:mms}
\subsection{AD-generated loads and boundary data}
Given smooth fields $\bphi^\ast(s)$ and $\bd^\ast(s)\in\Sph$, \cref{eq:ELphi,eq:ELd} define the loads that make them an exact solution:
\begin{equation}
\bff^\ast=-\partial_\alpha\bm{P}^\alpha,\qquad \bm{m}^\ast=\frac{\partial\overline{W}}{\partial\bd}-\partial_\alpha\bm{Q}^\alpha+\mu\,\bd^\ast,\qquad \bm{P}^\alpha=\frac{\partial\overline{W}}{\partial\ba_\alpha},\ \bm{Q}^\alpha=\frac{\partial\overline{W}}{\partial\bd_{,\alpha}},
\label{eq:mmsloads}
\end{equation}
all evaluated at $(\bphi^\ast,\bd^\ast)$. The scalar $\mu$ is free, because the normal component of the director load does no work (\cref{eq:ELd}). We implement $\overline{W}$ once as a JAX function of $(\ba_\alpha,\bd,\bd_{,\alpha},s)$, obtain $\bm{P}^\alpha,\bm{Q}^\alpha$ by reverse-mode AD and their divergences by forward-mode AD with respect to $s$. The continuous operator shares no code with the discrete one beyond the definition of $W$. Neumann data for load-controlled tests are the fluxes $\nu_\alpha\bm P^\alpha$ and $\nu_\alpha\bm Q^\alpha$ on the boundary, generated in the same way. Discrete loads are the consistent nodal loads $\bm{F}_I=\int_\Omega N_I\bff^\ast\dd s$ and $\bm{M}_I=\int_\Omega N_I\bm{m}^\ast\dd s$ ($5\times5$ Gauss rule per face). Manufactured fields are applied by homotopy, $\bphi^\ast(s;\lambda)=\bX(s)+\lambda\bm{u}^\ast(s)$ and $\bd^\ast(s;\lambda)=\mathcal{R}(\lambda\bm{\omega}^\ast(s))\bD(s)$ with Rodrigues' rotation $\mathcal R$, in eight increments of $\lambda$.

\subsection{Stability of manufactured states}
\label{sec:stability}
In a linear problem any smooth field is the unique solution of its manufactured problem. In a geometrically nonlinear shell it need not even be a stable equilibrium. A thin shell carrying the stresses of an arbitrary manufactured state is usually in compression somewhere, and if the state is a saddle of $\Pi$, Newton's method with energy-decreasing continuation converges to another branch: the test fails although the code is correct. During the preparation of this study, with straightforward choices of the manufactured fields and loads, the Hessian on the free degrees of freedom, evaluated at the interpolated exact state, had tens to hundreds of negative eigenvalues (\cref{tab:stability}), with global membrane-compression modes and director modes. Two parameters control these two families.

\paragraph{Membrane pre-tension $\beta$}
A uniform dilation $\beta\bX(s)$ superimposed on the displacement field puts the membrane in biaxial tension and stabilises the compression modes. It is part of the manufactured solution itself, so it changes the solution and increases the Green strains by about $\beta+\beta^2/2$.

\paragraph{Director tension $\mu$}
On the sphere, the Riemannian Hessian of $\Pi$ with respect to a director contains the term $-(\partial_{\bd}\Pi\cdot\bd)\,\bm{P}_{\bd}$ \cite{Absil2008}. With \cref{eq:mmsloads}, $\partial_{\bd}\Pi\cdot\bd=-\mu$ at the exact state, so the normal component of the director load contributes $+\mu\bm{P}_{\bd}$ to the Hessian. Removing the normal component of $\bm m^\ast$, a common choice, leaves a non-zero constraint reaction and can destabilise the director modes. Choosing it so that the constraint reaction vanishes ($\mu=0$ in \cref{eq:mmsloads}) and adding a tension $\mu>0$ stabilises them. The term does not change the exact solution, since its first variation vanishes at $\bd=\bd^\ast$. It does change the discrete problem: it adds the zeroth-order, consistent contribution $-\mu\int N_I\bd^\ast\cdot\bd_I$, which pulls the discrete directors towards $\bd^\ast$. Too large a $\mu$ could therefore make the director error look better than it is, which the parameter study below checks.

\paragraph{Design rules}
We use (R1) $\beta=0.15$; (R2) a vanishing constraint reaction plus $\mu=\mu_0:=k_sGt$, the transverse shear stiffness per unit area; (R3) a check of positive definiteness of the discrete Hessian at the interpolated exact state at all load levels before any convergence study. (R1)--(R2) do not restrict the deformation; (R3) is a cheap sparse eigenvalue computation. The values in (R1)--(R2) are a choice verified for the five problems of this paper, not a stability guarantee. (R3) is the actual criterion and must be repeated for every new manufactured problem.

\paragraph{Parameter study}
\Cref{tab:betamu} varies one parameter at a time around $(\beta,\mu)=(0.15,\mu_0)$ for a plate (MMS-1), a cylindrical panel (MMS-2) and a spherical cap (MMS-5). The results separate the roles of the two parameters.
\begin{itemize}
\item \textbf{$\mu$ decides stability.} With the vanishing constraint reaction but $\mu=0$, MMS-2 and MMS-5 have up to $56$ and $9$ negative eigenvalues and load stepping fails on the $16\times16$ and $32\times32$ meshes; MMS-1 is stable but fails on $8\times8$. A quarter of $\mu_0$ is not sufficient for MMS-2 (one negative eigenvalue, failure on the finer meshes). Both $\mu_0$ and $4\mu_0$ give stable states, optimal rates and three Newton iterations per increment in all three problems.
\item \textbf{$\beta$ is not needed for stability once $\mu=\mu_0$.} All three problems are stable for $\beta\in[0,0.25]$, and the smallest eigenvalue changes by at most a factor of about two. Pre-tension does improve the pre-asymptotic behaviour: for MMS-2 the director rate between $16\times16$ and $32\times32$ rises from $1.64$ ($\beta=0$) to $1.91$ ($\beta=0.15$). Without $\mu$, $\beta$ alone does not stabilise MMS-2 (\cref{tab:stability}).
\item \textbf{$\mu$ changes error constants, not rates.} Since the director tension adds a consistent zeroth-order term, the discrete solution depends on $\mu$. For MMS-1 the director error on $32\times32$ is $2.4\times10^{-3}$ for $\mu=0$, $6.9\times10^{-4}$ for $\mu_0$ and $1.0\times10^{-3}$ for $4\mu_0$, i.e.\ not monotone in $\mu$, while the rates stay at $1.97$--$2.03$. The term therefore cannot hide a rate deficiency, but error magnitudes from MMS studies with different $\mu$ are not comparable.
\end{itemize}
We therefore keep $(\beta,\mu)=(0.15,\mu_0)$ as a verified choice and regard (R3) as the actual test.

\begin{table}[t]
\centering\small
\caption{Number of negative eigenvalues of the discrete Hessian at the interpolated manufactured state ($16\times16$ mesh, maximum over four load levels) for different choices of membrane pre-tension and of the normal component of the director load. Configurations without (R1) use $\beta=0$; ``$\bm m^\ast\!\cdot\bd^\ast=0$'' removes the normal component.}
\label{tab:stability}
\resizebox{\textwidth}{!}{\begin{tabular}{lcccccccc}
\toprule
 & \multicolumn{2}{c}{MMS-1} & \multicolumn{2}{c}{MMS-2} & \multicolumn{2}{c}{MMS-4} & \multicolumn{2}{c}{MMS-5}\\
Normal part of director load & QS-C & QS-G & QS-C & QS-G & QS-C & QS-G & QS-C & QS-G\\
\midrule
no dilation, $\bm{m}^\ast\!\cdot\bd^\ast=0$ & 64 & 136 & 352 & 388 & 215 & 280 & 123 & 144\\
(R1), $\bm{m}^\ast\!\cdot\bd^\ast=0$ & 41 & 96 & 312 & 360 & 168 & 238 & 9 & 15\\
(R1), zero reaction & 0 & 0 & 20 & 56 & 0 & 4 & 9 & 9\\
(R1)+(R2) & 0 & 0 & 0 & 0 & 0 & 0 & 0 & 0\\
\bottomrule
\end{tabular}}
\end{table}

\begin{table}[t]
\centering\small
\caption{Sensitivity to the MMS parameters $\beta$ and $\mu$ (one at a time around the default $\beta=0.15$, $\mu=\mu_0=k_sGt$). neg: number of negative eigenvalues of the Hessian at the interpolated exact state ($16\times16$, maximum over four load levels, QS-C\,/\,QS-G). $\lambda_{\min}$: smallest eigenvalue at $\lambda=1$ (QS-G). Errors on the $32\times32$ mesh and rates between $16\times16$ and $32\times32$ (QS-G, eight load increments); ``fail'': load stepping did not reach $\lambda=1$ on the meshes given; $^\dagger$: failed on the $8\times8$ mesh only; $\varepsilon_{\max}$: maximum Green strain.}
\label{tab:betamu}
\begin{adjustbox}{max width=\textwidth}\begin{tabular}{llrrcccccccc}
\toprule
Problem & varied & $\beta$ & $\mu/\mu_0$ & $\varepsilon_{\max}$ & neg & $\lambda_{\min}$ & $e_{L^2}$ & rate & $e_{\bd}$ & rate & Newton\\
\midrule
MMS-1 & $\beta$ & 0.00 & 1 & 0.38 & 0/0 & $6.0\mathrm{e}{-5}$ & $6.70\mathrm{e}{-4}$ & 1.99 & $7.22\mathrm{e}{-4}$ & 1.97 & 3.0\\
 & $\beta$ & 0.05 & 1 & 0.44 & 0/0 & $6.8\mathrm{e}{-5}$ & $6.50\mathrm{e}{-4}$ & 1.99 & $7.05\mathrm{e}{-4}$ & 1.98 & 3.0\\
 & $\beta$ & 0.10 & 1 & 0.49 & 0/0 & $7.3\mathrm{e}{-5}$ & $5.96\mathrm{e}{-4}$ & 1.99 & $6.93\mathrm{e}{-4}$ & 1.98 & 3.0\\
 & default & 0.15 & 1 & 0.55 & 0/0 & $7.5\mathrm{e}{-5}$ & $5.30\mathrm{e}{-4}$ & 2.00 & $6.85\mathrm{e}{-4}$ & 1.98 & 3.0\\
 & $\beta$ & 0.25 & 1 & 0.67 & 0/0 & $7.9\mathrm{e}{-5}$ & $4.14\mathrm{e}{-4}$ & 2.00 & $6.79\mathrm{e}{-4}$ & 1.99 & 3.0\\
 & $\mu$ & 0.15 & 0 & 0.55 & 0/0 & $1.3\mathrm{e}{-5}$ & $5.80\mathrm{e}{-4}$ & 2.00 & $2.38\mathrm{e}{-3}$ & 2.03 & 3.5$^\dagger$\\
 & $\mu$ & 0.15 & 0.25 & 0.55 & 0/0 & $2.9\mathrm{e}{-5}$ & $5.50\mathrm{e}{-4}$ & 2.00 & $1.50\mathrm{e}{-3}$ & 2.00 & 3.0\\
 & $\mu$ & 0.15 & 4 & 0.55 & 0/0 & $2.5\mathrm{e}{-4}$ & $5.34\mathrm{e}{-4}$ & 2.00 & $1.03\mathrm{e}{-3}$ & 1.99 & 3.0\\
\midrule
MMS-2 & $\beta$ & 0.00 & 1 & 0.49 & 0/0 & $1.5\mathrm{e}{-5}$ & $1.01\mathrm{e}{-3}$ & 1.92 & $2.88\mathrm{e}{-3}$ & 1.64 & 3.0\\
 & $\beta$ & 0.05 & 1 & 0.55 & 0/0 & $2.0\mathrm{e}{-5}$ & $1.08\mathrm{e}{-3}$ & 1.98 & $2.13\mathrm{e}{-3}$ & 1.80 & 3.0\\
 & $\beta$ & 0.10 & 1 & 0.61 & 0/0 & $2.4\mathrm{e}{-5}$ & $1.13\mathrm{e}{-3}$ & 1.99 & $1.78\mathrm{e}{-3}$ & 1.87 & 3.0\\
 & default & 0.15 & 1 & 0.67 & 0/0 & $2.7\mathrm{e}{-5}$ & $1.04\mathrm{e}{-3}$ & 1.99 & $1.58\mathrm{e}{-3}$ & 1.91 & 3.0\\
 & $\beta$ & 0.25 & 1 & 0.82 & 0/0 & $3.1\mathrm{e}{-5}$ & $7.49\mathrm{e}{-4}$ & 1.99 & $1.33\mathrm{e}{-3}$ & 1.96 & 3.0\\
 & $\mu$ & 0.15 & 0 & 0.67 & 20/56 & $-9.2\mathrm{e}{-6}$ & \multicolumn{5}{c}{fail ($16^2$, $32^2$)}\\
 & $\mu$ & 0.15 & 0.25 & 0.67 & 0/1 & $-2.0\mathrm{e}{-7}$ & \multicolumn{5}{c}{fail ($16^2$, $32^2$)}\\
 & $\mu$ & 0.15 & 4 & 0.67 & 0/0 & $1.3\mathrm{e}{-4}$ & $1.05\mathrm{e}{-3}$ & 2.00 & $1.87\mathrm{e}{-3}$ & 1.96 & 3.0\\
\midrule
MMS-5 & $\beta$ & 0.00 & 1 & 0.20 & 0/0 & $1.6\mathrm{e}{-5}$ & $1.41\mathrm{e}{-3}$ & 2.00 & $3.60\mathrm{e}{-3}$ & 1.99 & 3.0\\
 & $\beta$ & 0.05 & 1 & 0.16 & 0/0 & $1.6\mathrm{e}{-5}$ & $1.63\mathrm{e}{-3}$ & 2.00 & $3.34\mathrm{e}{-3}$ & 2.00 & 3.0\\
 & $\beta$ & 0.10 & 1 & 0.20 & 0/0 & $1.6\mathrm{e}{-5}$ & $1.89\mathrm{e}{-3}$ & 2.00 & $3.12\mathrm{e}{-3}$ & 2.00 & 3.0\\
 & default & 0.15 & 1 & 0.25 & 0/0 & $1.6\mathrm{e}{-5}$ & $2.14\mathrm{e}{-3}$ & 2.00 & $2.91\mathrm{e}{-3}$ & 2.00 & 3.0\\
 & $\beta$ & 0.25 & 1 & 0.36 & 0/0 & $1.6\mathrm{e}{-5}$ & $2.11\mathrm{e}{-3}$ & 2.00 & $2.54\mathrm{e}{-3}$ & 2.00 & 3.0\\
 & $\mu$ & 0.15 & 0 & 0.25 & 9/9 & $1.8\mathrm{e}{-7}$ & \multicolumn{5}{c}{fail ($16^2$, $32^2$)}\\
 & $\mu$ & 0.15 & 0.25 & 0.25 & 0/0 & $4.1\mathrm{e}{-6}$ & $1.80\mathrm{e}{-3}$ & 2.00 & $1.77\mathrm{e}{-3}$ & 1.99 & 3.0\\
 & $\mu$ & 0.15 & 4 & 0.25 & 0/0 & $6.2\mathrm{e}{-5}$ & $2.48\mathrm{e}{-3}$ & 1.99 & $4.08\mathrm{e}{-3}$ & 1.99 & 3.0\\
\bottomrule
\end{tabular}\end{adjustbox}
\end{table}

\subsection{Error measures and range of validity}
Relative errors are computed with a $5\times5$ Gauss rule per face against the exact fields,
\begin{equation}
e_{L^2}=\frac{\|\bx^h-\bphi^\ast\|_{L^2}}{\|\bphi^\ast-\bX\|_{L^2}},\qquad e_{H^1}=\frac{|\bx^h-\bphi^\ast|_{H^1}}{|\bphi^\ast-\bX|_{H^1}},\qquad e_{\bd}=\frac{\|\hat\bd^h-\bd^\ast\|_{L^2}}{\|\bd^\ast-\bD\|_{L^2}},
\end{equation}
where $\hat\bd^h=\bd^h/\|\bd^h\|$, norms are taken over the reference surface, and the $H^1$ seminorm uses the reference metric. For bilinear elements the expected rates are $2$, $1$ and $2$.

The manufactured states (\cref{tab:mmsmag}) combine large rotations with large strains. The two must be distinguished. Large rotations are the regime the formulation is designed for. Green strains of up to $0.75$ are far outside the physical range of the SVK law. They are used deliberately, because code verification must exercise every nonlinear term at full strength \cite{OberkampfRoy2010}; they demonstrate that the discrete equations are solved correctly, not that the material law is valid there. The strains are caused mainly by the large deflections; without pre-tension ($\beta=0$) they still reach $0.38$, $0.49$ and $0.20$ in MMS-1, -2 and -5 (\cref{tab:betamu}). \Cref{tab:validity} summarises what the verification does and does not establish.

\begin{table}[t]
\centering\small
\caption{Range of validity: what the verification establishes and what it does not.}
\label{tab:validity}
\begin{adjustbox}{max width=\textwidth}
\begin{tabular}{p{0.17\textwidth}p{0.24\textwidth}p{0.27\textwidth}p{0.27\textwidth}}
\toprule
Quantity & Range exercised & Established & Not established\\
\midrule
rotations & up to \SI{90}{\degree} (MMS), $2\pi$ (roll-up) & finite-rotation kinematics, exponential map, chart rebasing & --\\
shear angles & up to \SI{74}{\degree} & all nonlinear shear terms & physical adequacy of first-order shear kinematics at such angles\\
Green strains & up to $0.75$ & all nonlinear membrane and bending terms of the discrete energy & validity of SVK beyond small strains; other material laws\\
slenderness & $L/t=10$ to $10^4$ & absence of shear locking (edge shear) & three-dimensional effects (thickness change, normal stress)\\
meshes & regular, smooth, random, unstructured & optimal rates on asymptotically parallelogram meshes & optimal director rates on random meshes (\cref{sec:meshquality})\\
derivatives & residual, tangent, $\bm K'$ & consistency (quadratic convergence, buckling) & sensitivities of complete simulations (adjoint, implicit)\\
\bottomrule
\end{tabular}
\end{adjustbox}
\end{table}

\section{Verification}
\label{sec:verif}

\subsection{Rank and patch tests}
\label{sec:basic}
\Cref{tab:basic} summarises three elementary tests. In the rank test the stiffness matrix of a single free element is computed at the reference state for a flat and a warped distorted quadrilateral and for $t=0.1$ and $t=0.001$. Every variant has exactly six zero eigenvalues: no spurious zero-energy mode exists for any quadrature, and no drilling degree of freedom is needed, because the rotation about the normal involves only in-plane vertex displacements.

The patch tests use the distorted five-element patch of MacNeal and Harder \cite{MacNealHarder1985} ($0.24\times0.12$, $t=0.001$, $E=10^6$, $\nu=0.25$), with exact boundary values and free interior vertices. The membrane test prescribes a linear displacement field. It is passed to machine precision by all four variants, both in the linear setting and with a finite affine stretch of 20\,\%, for which the discrete Green strain is again constant and is reproduced exactly. The bending test prescribes a quadratic deflection with linear director rotations, i.e.\ a constant curvature with vanishing transverse shear. With edge-tied shear the chord slope of a quadratic deflection equals the mean of the end slopes, so \cref{eq:edgeshear} vanishes identically and the patch test is passed. Pointwise (full) shear fails it by 24--33\,\%. The edge--diagonal tying of \cref{rem:ed} fails all patch tests on this patch.

\begin{table}[t]
\centering\small
\caption{Rank test (number of zero eigenvalues of a single free element) and relative nodal errors in the patch tests on the distorted five-element patch.}
\label{tab:basic}
\begin{adjustbox}{max width=\textwidth}\begin{tabular}{lcccc}
\toprule
 & zero modes & membrane & membrane, finite & bending \\
Variant & (flat/warped, $t=0.1,0.001$) & (linear) & stretch (20\,\%) & (linear)\\
\midrule
QS-C & 6 & $1.8\mathrm{e}{-16}$ & $3.5\mathrm{e}{-16}$ & $1.2\mathrm{e}{-12}$ \\
QS-G & 6 & $1.8\mathrm{e}{-16}$ & $6.9\mathrm{e}{-16}$ & $3.8\mathrm{e}{-12}$ \\
QS-G-F & 6 & $1.8\mathrm{e}{-16}$ & $6.9\mathrm{e}{-16}$ & $3.3\mathrm{e}{-1}$ \\
QS-C-F & 6 & $1.8\mathrm{e}{-16}$ & $3.5\mathrm{e}{-16}$ & $2.4\mathrm{e}{-1}$ \\
edge--diagonal (Rem.~\ref{rem:ed}) & 6 & $5.0\mathrm{e}{-1}$ & $3.8\mathrm{e}{-1}$ & $4.5\mathrm{e}{-1}$ \\
\bottomrule
\end{tabular}\end{adjustbox}
\end{table}

\subsection{Manufactured problems}
\begin{figure}[t]
\centering
\includegraphics[width=\textwidth]{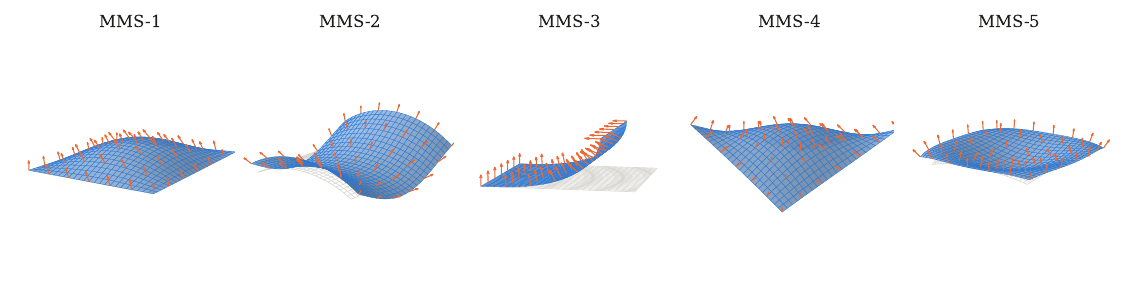}
\caption{Manufactured configurations at $\lambda=1$ (true scale): reference surface (grey), deformed mid-surface (blue) and directors $\bd^\ast$ (orange).}
\label{fig:mmsstates}
\end{figure}

Five manufactured problems were designed to exercise all terms of the energy on reference surfaces of zero, positive and negative Gaussian curvature (\cref{fig:mmsstates,tab:mmsmag}; complete definitions in \ref{app:fields}). MMS-1, -2, -4 and -5 use the design rules (R1)--(R2) of \cref{sec:stability}, and (R3) was checked for them (\cref{tab:stability}); MMS-3 is an inextensional pure-bending state with $\beta=\mu=0$. All use $E=1$, $\nu=0.3$, $k_s=5/6$ and Dirichlet data on the whole boundary, except the locking study of \cref{sec:locking}.

\begin{description}
\item[MMS-1] Flat square plate, $L=1$, $t=0.05$, with finite membrane stretching, deflection and director rotations that are independent of the normal rotation. The resulting transverse shear angles are large.
\item[MMS-2] Cylindrical panel of radius $R=1$ and aperture $1.2$\,rad, $t=0.02$, with a combination of bending about both axes and finite shear.
\item[MMS-3] Inextensional roll-up of a flat square plate, $\bphi^\ast=(x_1(s^1),s^2,x_3(s^1))$ with tangent angle $\vartheta(s^1)=\tfrac{\pi}{2}(s^1)^2$, so that the free end rotates by \SI{90}{\degree}. The director equals the deformed normal, so membrane and shear strains vanish identically and the state is pure, non-uniform bending. The arc-length integrals $x_1=\int_0^{s^1}\cos\vartheta$ and $x_3=\int_0^{s^1}\sin\vartheta$ are evaluated by 40-point Gauss--Legendre quadrature inside the differentiable field definition. This problem is the Kirchhoff limit and is used for the locking study with $t\in\{10^{-1},10^{-2},10^{-3},10^{-4}\}$.
\item[MMS-4] Hyperbolic paraboloid $\bX=(s^1,s^2,s^1s^2)$ on $[-\tfrac12,\tfrac12]^2$ ($K<0$), $t=0.02$, solved on regular, smoothly distorted and randomly distorted meshes.
\item[MMS-5] Spherical cap of radius $R=1$ (gnomonic parametrisation), $t=0.01$, with a localised indentation of the crown and director rotations up to \SI{40}{\degree}.
\end{description}

\begin{table}[t]
\centering\small
\caption{Manufactured problems: reference geometry and size of the manufactured state at $\lambda=1$ (maxima over the domain). Shear angle: angle between $\bd^\ast$ and the deformed normal.}
\label{tab:mmsmag}
\begin{adjustbox}{max width=\textwidth}\begin{tabular}{llccccc}
\toprule
Problem & Reference surface & $t/L$ & max.\ & max.\ shear & max.\ Green & $\max\|\bm u^\ast\|/L$\\
 & & & rotation & angle & strain & \\
\midrule
MMS-1 & plane & 0.05 & \SI{33}{\degree} & \SI{50}{\degree} & 0.55 & 0.30\\
MMS-2 & cylinder, $R=L$ & 0.02 & \SI{35}{\degree} & \SI{74}{\degree} & 0.67 & 0.37\\
MMS-3 & plane (Kirchhoff, $\bd^\ast=\bm n^\ast$) & $10^{-4}$--$10^{-1}$ & \SI{90}{\degree} & \SI{0}{\degree} & 0.00 & 0.49\\
MMS-4 & hyperbolic paraboloid & 0.02 & \SI{30}{\degree} & \SI{55}{\degree} & 0.75 & 0.30\\
MMS-5 & sphere, $R=L$ & 0.01 & \SI{40}{\degree} & \SI{13}{\degree} & 0.25 & 0.30\\
\bottomrule
\end{tabular}\end{adjustbox}
\end{table}

\subsection{Convergence}
\begin{figure}[t]
\centering
\includegraphics[width=0.92\textwidth]{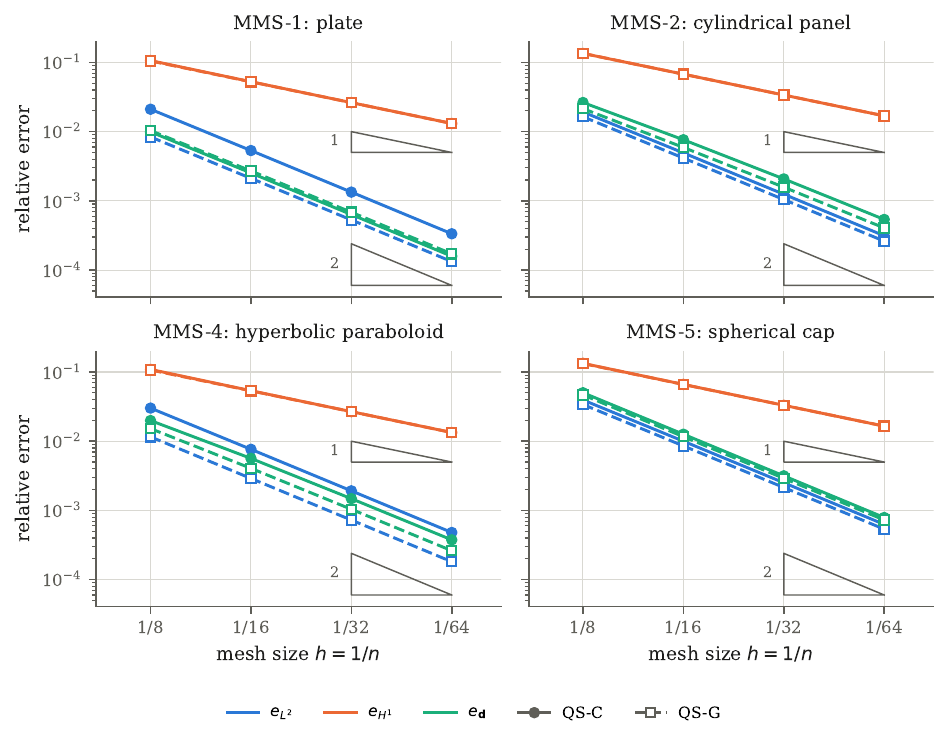}
\caption{Convergence for the manufactured problems MMS-1, MMS-2, MMS-4 (regular mesh) and MMS-5. Filled markers and solid lines: QS-C; open markers and dashed lines: QS-G. Triangles indicate slopes 1 and 2.}
\label{fig:mmsconv}
\end{figure}

Each problem is solved on $n\times n$ meshes with $n\in\{8,16,32,64\}$ (up to $21\,125$ dofs) in eight load increments from the undeformed configuration (\cref{fig:mmsconv}; errors and rates in \cref{tab:mmsrates}, \ref{app:tables}). On every problem and for both variants the observed rates on the two finest meshes are $1.99$--$2.00$ in $L^2$, $1.00$ in $H^1$ and $1.95$--$2.00$ for the director, i.e.\ the optimal rates of bilinear interpolation. Here and in the following, ``optimal'' and ``close to optimal'' describe observed rates in the cases studied, measured against the rates expected for bilinear interpolation of smooth solutions; they are not a convergence proof for the nonlinear discrete problem, whose a priori analysis we do not attempt. Already between the two coarsest meshes the position rates are within $2\,\%$ of these values and the director rates lie between $1.79$ and $2.00$. QS-G has a smaller $L^2$ constant than QS-C, while the $H^1$ errors agree to three digits, as expected for two variants that differ only in a quadrature rule (\cref{prop:equiv}). Newton's method needed three iterations per load increment on all meshes, which confirms that the AD tangent is consistent, including the exponential map and the director loads.

\subsection{Shear locking}
\label{sec:locking}
Low-order shell elements are prone to several locking mechanisms: transverse shear locking, membrane locking in bending-dominated curved shells \cite{Pitkaranta1992,ChapelleBathe1998}, and, in solid-shell and embedded formulations, further mechanisms such as thickness and surface locking \cite{HauptmannSchweizerhof1998,Klinkel2006,Schillinger2018}. The edge-tied shear of the present formulation addresses transverse shear locking, which this section verifies; membrane locking of the vertex variant on coarse curved meshes is visible in the benchmarks of \cref{sec:obstacle}.

Locking cannot be detected by an MMS test in which the whole boundary carries Dirichlet data. For a nearly inextensible plate the deformation is then essentially determined by the boundary motion, and a locked discretisation reproduces it as well as a locking-free one. We verified this for $L/t=100$: with Dirichlet data on the whole boundary, the $H^1$ errors of QS-G, QS-G-F and QS-C-F on $16\times16$ and $32\times32$ meshes agree to within $0.15\,\%$, although QS-G-F and QS-C-F lock severely in the load-controlled setting below. The locking study therefore uses a load-controlled setting. The edge $s^1=0$ is clamped, and the other three edges carry the exact tractions and boundary director loads, which are generated by AD from the fluxes $\bm P^\alpha,\bm Q^\alpha$ exactly like the body loads. MMS-3 is a pure-bending, Kirchhoff-limit state, so the exact solution is independent of $t$ while the loads scale with $t^3$. Any growth of the error with the slenderness $L/t$ is therefore locking.

\begin{figure}[t]
\centering
\includegraphics[width=0.8\textwidth]{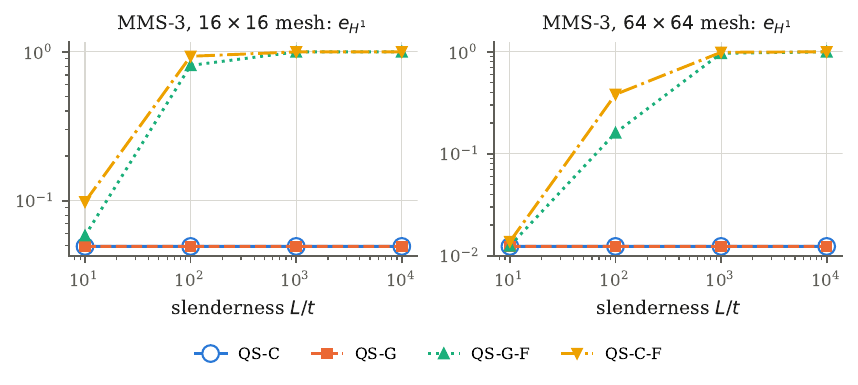}
\caption{Locking study (MMS-3, clamped--free): relative $H^1$ error versus slenderness on the $16\times16$ and $64\times64$ meshes.}
\label{fig:locking}
\end{figure}

\Cref{fig:locking,tab:locking} show the $H^1$ errors for $L/t$ from $10$ to $10^4$. For both edge-shear variants the errors are independent of the thickness to three significant digits, and the observed rates match those of bilinear interpolation ($1.00$ in $H^1$, $1.99$--$2.00$ in $L^2$) at every thickness. This also verifies the AD-generated Neumann data. The pointwise-shear variants lock as expected. Already at $L/t=100$ their error on the $64\times64$ mesh is $16\,\%$ (QS-G-F) and $38\,\%$ (QS-C-F), and for $L/t\ge10^3$ the discrete solutions barely move from the reference configuration, giving relative errors close to $100\,\%$ on all meshes.

The number of Newton iterations per increment grows with the slenderness for the locking-free variants: up to 5 at $L/t=10$, up to 9 at $10^2$, up to 22 at $10^3$, and between 4 and 34 at $10^4$, where 16 increments were used. This reflects the ratio $(L/t)^2$ between membrane and bending stiffness in a nearly inextensible deformation with dead loads. At $L/t=10^4$ the smallest eigenvalue of the tangent on the $64\times64$ mesh is of order $10^{-16}$ (in the units of the problem). The round-off stagnation acceptance of \cref{sec:solution} then becomes unsafe: during the preparation of this study it accepted insufficiently converged iterates, and the $L^2$ and director errors on the finest mesh rose instead of falling. With stagnation acceptance disabled and a relative tolerance of $10^{-12}$, Newton's method converges quadratically to residuals of order $10^{-15}$, and the errors reported in \cref{tab:locking} are recovered. Starting Newton directly from the interpolated exact state yields the same solution, which confirms that it is the discrete equilibrium. We report this because it is a practical pitfall for very thin shells in double precision. Residual-based convergence criteria must account for the smallest stiffness of the problem, not only for the size of the load.

\begin{table}[t]
\centering\small
\caption{Locking study (MMS-3): relative $H^1$ error on the $64\times64$ mesh and observed $H^1$ rate between the $32\times32$ and $64\times64$ meshes at $L/t=10^4$.}
\label{tab:locking}
\begin{adjustbox}{max width=\textwidth}\begin{tabular}{lccccc}
\toprule
Variant & $L/t=10^{1}$ & $L/t=10^{2}$ & $L/t=10^{3}$ & $L/t=10^{4}$ & rate ($L/t=10^4$)\\
\midrule
QS-C & $1.23\mathrm{e}{-2}$ & $1.23\mathrm{e}{-2}$ & $1.23\mathrm{e}{-2}$ & $1.23\mathrm{e}{-2}$ & 1.00\\
QS-G & $1.23\mathrm{e}{-2}$ & $1.23\mathrm{e}{-2}$ & $1.23\mathrm{e}{-2}$ & $1.23\mathrm{e}{-2}$ & 1.00\\
QS-G-F & $1.25\mathrm{e}{-2}$ & $1.60\mathrm{e}{-1}$ & $9.67\mathrm{e}{-1}$ & $1.00\mathrm{e}{0}$ & 0.00\\
QS-C-F & $1.38\mathrm{e}{-2}$ & $3.82\mathrm{e}{-1}$ & $9.89\mathrm{e}{-1}$ & $1.00\mathrm{e}{0}$ & 0.00\\
\bottomrule
\end{tabular}\end{adjustbox}
\end{table}

\subsection{Mesh quality: distorted and unstructured meshes}
\label{sec:meshquality}
\label{sec:distortion}
\label{sec:unstructured}
\begin{figure}[t]
\centering
\includegraphics[width=0.72\textwidth]{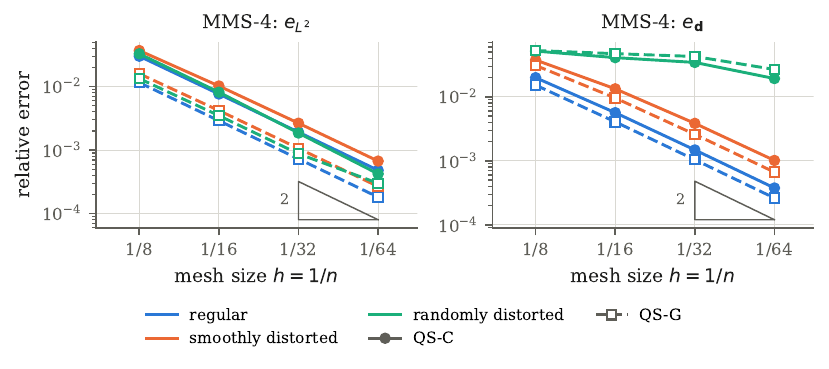}\\[1ex]
\includegraphics[width=0.78\textwidth]{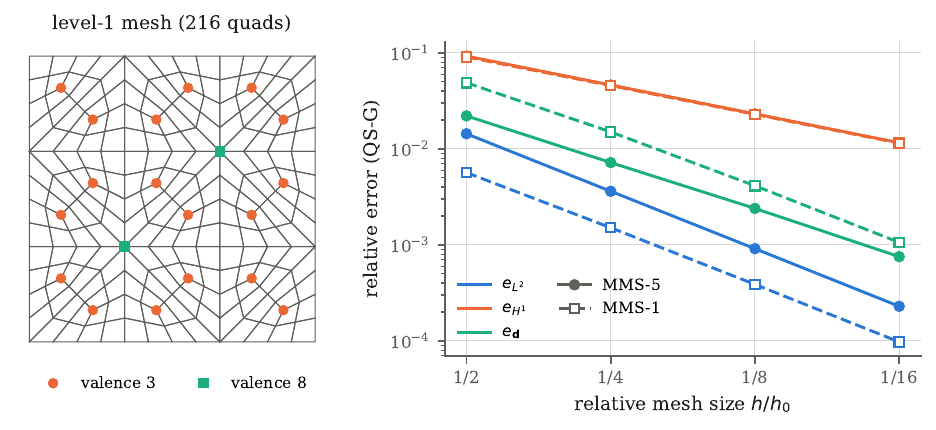}
\caption{Mesh quality. Top: MMS-4 on regular, smoothly distorted and randomly distorted meshes, position error in $L^2$ (left) and director error (right); line and marker styles as in \cref{fig:mmsconv}. Bottom: unstructured all-quad mesh with extraordinary vertices (level 1) and convergence under bilinear subdivision (QS-G).}
\label{fig:distortion}
\end{figure}

\Cref{tab:meshquality,fig:distortion} compare four mesh families. In the \emph{smoothly distorted} family (MMS-4) the regular grid is mapped by a smooth diffeomorphism, so elements are non-affine on every mesh but become parallelograms as $h\to0$. In the \emph{randomly distorted} family every interior vertex of every mesh is perturbed independently by up to $\pm0.2h$, so elements remain non-parallelograms at all scales. The \emph{unstructured} family starts from a $3\times3$ grid split into triangles with alternating diagonals, each split into three quadrilaterals through its centroid and edge midpoints, which gives $18$ interior vertices of valence $3$ and two of valence $8$, and refines by bilinear subdivision (MMS-1, MMS-4, MMS-5).

\begin{table}[t]
\centering\small
\caption{Errors on the finest mesh and observed rates between the two finest meshes for four mesh families (regular, smoothly and randomly distorted: MMS-4 on $64\times64$; unstructured: $13\,824$ faces after four subdivisions). Complete unstructured results in \cref{tab:unstructured}.}
\label{tab:meshquality}
\begin{adjustbox}{max width=\textwidth}\begin{tabular}{lllccccccc}
\toprule
Mesh family & Problem & Variant & finest mesh & $e_{L^2}$ & rate & $e_{H^1}$ & rate & $e_{\bd}$ & rate\\
\midrule
regular & MMS-4 & QS-C & $64^2$ & $4.80\mathrm{e}{-4}$ & 2.00 & $1.34\mathrm{e}{-2}$ & 1.00 & $3.76\mathrm{e}{-4}$ & 1.98\\
 &  & QS-G & $64^2$ & $1.82\mathrm{e}{-4}$ & 2.00 & $1.34\mathrm{e}{-2}$ & 1.00 & $2.62\mathrm{e}{-4}$ & 1.99\\
\addlinespace
smoothly distorted & MMS-4 & QS-C & $64^2$ & $6.71\mathrm{e}{-4}$ & 1.98 & $1.54\mathrm{e}{-2}$ & 1.00 & $1.01\mathrm{e}{-3}$ & 1.92\\
 &  & QS-G & $64^2$ & $2.67\mathrm{e}{-4}$ & 2.00 & $1.54\mathrm{e}{-2}$ & 1.00 & $6.65\mathrm{e}{-4}$ & 1.96\\
\addlinespace
randomly distorted & MMS-4 & QS-C & $64^2$ & $4.21\mathrm{e}{-4}$ & 2.14 & $1.56\mathrm{e}{-2}$ & 0.99 & $1.93\mathrm{e}{-2}$ & 0.84\\
 &  & QS-G & $64^2$ & $3.00\mathrm{e}{-4}$ & 1.55 & $1.58\mathrm{e}{-2}$ & 0.96 & $2.67\mathrm{e}{-2}$ & 0.67\\
\addlinespace
unstructured & MMS-1 & QS-C & 13824 & $1.95\mathrm{e}{-4}$ & 1.96 & $1.15\mathrm{e}{-2}$ & 1.01 & $1.22\mathrm{e}{-3}$ & 1.90\\
 &  & QS-G & 13824 & $9.74\mathrm{e}{-5}$ & 1.99 & $1.14\mathrm{e}{-2}$ & 1.00 & $1.06\mathrm{e}{-3}$ & 1.96\\
 & MMS-4 & QS-C & 13824 & $2.99\mathrm{e}{-4}$ & 1.97 & $1.29\mathrm{e}{-2}$ & 1.01 & $2.01\mathrm{e}{-3}$ & 1.75\\
 &  & QS-G & 13824 & $1.55\mathrm{e}{-4}$ & 1.99 & $1.29\mathrm{e}{-2}$ & 1.00 & $1.81\mathrm{e}{-3}$ & 1.83\\
 & MMS-5 & QS-C & 13824 & $3.06\mathrm{e}{-4}$ & 1.98 & $1.16\mathrm{e}{-2}$ & 1.00 & $8.22\mathrm{e}{-4}$ & 1.70\\
 &  & QS-G & 13824 & $2.29\mathrm{e}{-4}$ & 1.99 & $1.16\mathrm{e}{-2}$ & 1.00 & $7.53\mathrm{e}{-4}$ & 1.67\\
\bottomrule
\end{tabular}\end{adjustbox}
\end{table}

On smoothly distorted meshes all rates stay optimal, with slightly larger constants. On unstructured meshes the position rates are close to optimal from the coarsest level on ($L^2$ rates $\ge1.85$, $H^1$ rates $\ge0.99$) and optimal on the finest pair. The director rates are lower but improve under refinement, from $1.45$--$1.70$ on the first pair of levels to $1.67$--$1.96$ on the last (\cref{tab:unstructured}), as the fraction of non-parallelogram faces shrinks; the improvement is fastest for MMS-1 and slowest for the doubly curved MMS-5. On randomly distorted meshes the $H^1$ position rates stay close to $1$ ($0.96$--$0.99$), the $L^2$ rates fluctuate ($2.14$ and $1.55$ on the finest pair), and the director error decreases only slowly (rates $0.84$ and $0.67$), reaching $50$--$100$ times its regular-mesh value.

This is a property of the shear space, not of the implementation. The discrete transverse shear field is the image of the lowest-order rotated Raviart--Thomas space under the bilinear map (\cref{prop:equiv}). Arnold, Boffi and Falk \cite{ABF2005} proved that this space loses its approximation properties on quadrilateral meshes that are not asymptotically parallelogram, while the bilinear space for the positions retains them \cite{ABF2002}. In the shear-dominated MMS-4 ($t=0.02$, shear angles up to \SI{55}{\degree}) the director is essentially determined by the shear strain and inherits the deficiency. Because the shear interpolation is that of MITC4, the same limitation applies to MITC4. \Cref{tab:meshrec} turns these observations into recommendations; a systematic study of mesh smoothing is beyond the scope of this paper.

\begin{table}[t]
\centering\small
\caption{Recommendations for mesh generation and refinement with this element family (and MITC4).}
\label{tab:meshrec}
\begin{adjustbox}{max width=\textwidth}
\begin{tabular}{p{0.3\textwidth}p{0.32\textwidth}p{0.32\textwidth}}
\toprule
Situation & Recommendation & Evidence\\
\midrule
generating quad meshes & smooth mappings, structured or block-structured meshes; extraordinary vertices are admissible & optimal rates on smooth meshes; optimal position rates and director rates $1.67$--$1.96$ on unstructured meshes (\cref{tab:meshquality})\\
refining & bilinear (or smoother) subdivision, which makes faces asymptotically parallelogram & director rates improve with every subdivision level (\cref{tab:unstructured})\\
avoid & independent random perturbations at every refinement level; strongly non-parallelogram faces in shear-dominated regions & director rates $0.67$--$0.84$\\
quadrature on curved, membrane-dominated shells & QS-G ($2\times2$ Gauss); use QS-C only where its corner-stencil form is needed & QS-C stiffer on coarse curved meshes (\cref{sec:obstacle})\\
thin shells, $L/t\ge10^3$ & tight residual tolerance relative to the smallest stiffness; no stagnation acceptance & locking study, \cref{sec:locking}\\
verification on distorted meshes & interpret director rates with the approximation theory of the shear space & \cref{sec:meshquality}\\
\bottomrule
\end{tabular}
\end{adjustbox}
\end{table}

\section{Benchmarks}
\label{sec:bench}
\subsection{Linear shell obstacle course}
\label{sec:obstacle}
\begin{figure}[t]
\centering
\includegraphics[width=\textwidth]{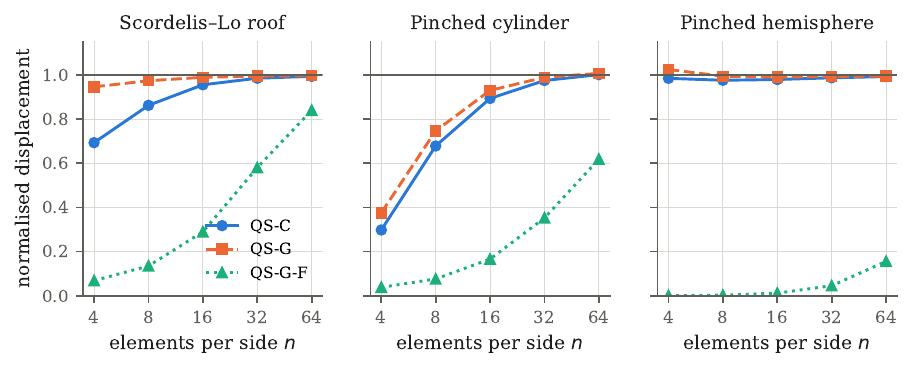}
\caption{Linear obstacle course: displacements normalised by the reference values.}
\label{fig:linear}
\end{figure}

The three problems of the shell obstacle course \cite{MacNealHarder1985,Belytschko1985} are solved by a single Newton step from the reference state, which is the linearised problem, on $n\times n$ meshes of the symmetric part with symmetry conditions as described in \cref{sec:discrete}:
\begin{itemize}
\item the Scordelis--Lo roof ($R=25$, $L=50$, $t=0.25$, $E=4.32\times10^8$, $\nu=0$, self-weight $90$ per unit area, rigid diaphragms; vertical displacement at the midpoint of the free edge, reference $0.3024$ \cite{Belytschko1985});
\item the pinched cylinder with rigid diaphragms ($R=300$, $L=600$, $t=3$, $E=3\times10^6$, $\nu=0.3$, $P=1$; reference $1.8248\times10^{-5}$ \cite{Belytschko1985});
\item the pinched hemisphere with an \SI{18}{\degree} hole ($R=10$, $t=0.04$, $E=6.825\times10^7$, $\nu=0.3$, $F=\pm2$; reference $0.094$ \cite{MacNealHarder1985}).
\end{itemize}
The results are normalised by the reference values (\cref{fig:linear}, \cref{tab:linear}).

As expected from \cref{tab:mitc4}, QS-G reproduces the known behaviour of MITC4 \cite{DvorkinBathe1984,KoLeeBathe2017}. It converges rapidly for the Scordelis--Lo roof and the hemisphere and approaches the reference for the bending-dominated pinched cylinder from below (0.376, 0.747, 0.930, 0.989 on $4\times4$ to $32\times32$ meshes). QS-C converges to the same values but is stiffer on coarse meshes for the two membrane-dominated problems: 0.693 versus 0.946 for the roof on the $4\times4$ mesh. This is membrane locking, which the vertex quadrature aggravates because the parasitic membrane strains of curved bilinear elements are largest at the vertices. Both edge-shear variants converge to within 0.1--0.8\,\% of the references on the $64\times64$ mesh. The pointwise-shear variant QS-G-F locks severely in all three problems, with $15.6\,\%$ of the reference in the hemisphere at $64\times64$, which confirms that the edge shear is indispensable.

\begin{table}[t]
\centering\small
\caption{Linear obstacle course: normalised displacements.}
\label{tab:linear}
\begin{adjustbox}{max width=\textwidth}\begin{tabular}{llccccc}
\toprule
Problem (reference) & Variant & $4\times4$ & $8\times8$ & $16\times16$ & $32\times32$ & $64\times64$\\
\midrule
Scordelis–Lo roof (0.3024) & QS-C & 0.693 & 0.862 & 0.955 & 0.985 & 0.994\\
 & QS-G & 0.946 & 0.973 & 0.989 & 0.994 & 0.997\\
 & QS-G-F & 0.069 & 0.135 & 0.290 & 0.580 & 0.840\\
\midrule
Pinched cylinder ($1.8248\times10^{-5}$) & QS-C & 0.298 & 0.678 & 0.894 & 0.975 & 1.001\\
 & QS-G & 0.376 & 0.747 & 0.930 & 0.989 & 1.007\\
 & QS-G-F & 0.039 & 0.077 & 0.166 & 0.353 & 0.619\\
\midrule
Pinched hemisphere (0.0940) & QS-C & 0.984 & 0.976 & 0.979 & 0.987 & 0.992\\
 & QS-G & 1.025 & 0.994 & 0.990 & 0.993 & 0.995\\
 & QS-G-F & 0.001 & 0.003 & 0.012 & 0.046 & 0.156\\
\bottomrule
\end{tabular}\end{adjustbox}
\end{table}

\subsection{Cantilevers under end shear force and end moment}
\label{sec:cantilevers}
\label{sec:rollup}
\begin{figure}[t]
\centering
\includegraphics[width=\textwidth]{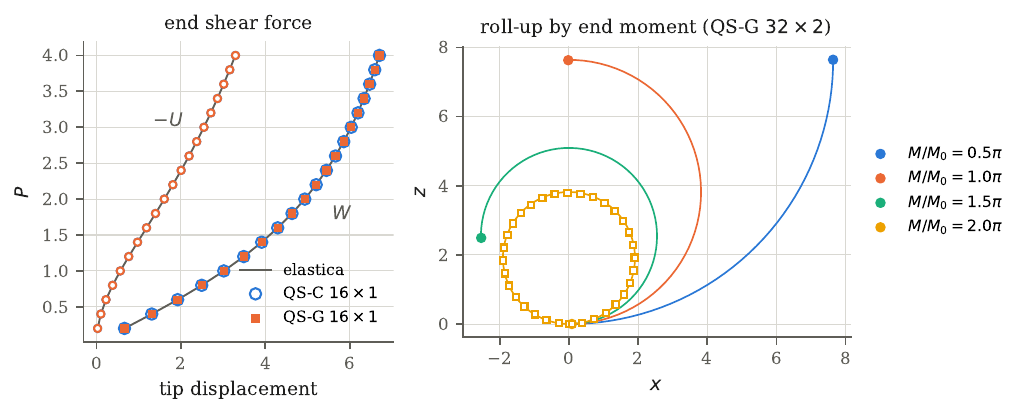}
\caption{Left: tip displacements of the cantilever under an end shear force compared with the elastica (QS-C and QS-G coincide). Right: roll-up by an end moment; lines are the exact circular configurations, filled markers the computed tip positions, open markers the computed final configuration (QS-G, $32\times2$).}
\label{fig:cantilevers}
\end{figure}

Two classical large-rotation tests use a cantilevered strip ($b=1$, $t=0.1$, $E=1.2\times10^6$, $\nu=0$) \cite{Sze2004}; results are in \cref{tab:cantilever,fig:cantilevers}.
\begin{itemize}
\item \textbf{End shear force} ($L=10$, dead load up to $P=4$, 20 increments). Since $\nu=0$, the strip behaves like an inextensible elastica up to effects of order $(t/L)^2$, and we compute the reference by solving $EI\vartheta''+P\cos\vartheta=0$, $\vartheta(0)=\vartheta'(L)=0$, to $10^{-12}$ with $PL^2/EI=4$ \cite{Mattiasson1981}: $-U=3.2894$, $W=6.6996$. The tip displacements deviate by $0.11\,\%$ and $0.08\,\%$ on the standard $16\times1$ mesh and by $0.015\,\%$ and $0.012\,\%$ on $64\times4$, with 4--5 Newton iterations per increment. QS-C and QS-G coincide, because all strains are constant within each face of the strip.
\item \textbf{Roll-up by an end moment} ($L=12$, conservative moment up to $M=2\pi M_0$, $M_0=EI/L$, 40 increments of \SI{9}{\degree}). The exact solution is a full circle with the tip returning to the clamped end. The moment is a nodal potential $-M\psi$ with $\psi$ the accumulated planar rotation of the tip directors; the test cannot be solved without chart rebasing, since the exponential chart is valid only below $\pi$. Newton's method converged in four iterations per increment. The computed tip rotation relative to $2\pi$ is 1.0282 on the $16\times1$ mesh and 1.0070 on the $32\times2$ mesh for both variants\unskip, and the tip-position error decreases from $0.33$ to $0.084$ between the $16\times1$ and $32\times2$ meshes (ratio $3.9$, second order).
\end{itemize}

\begin{table}[t]
\centering\small
\caption{Tip displacements of the cantilever benchmarks at the maximum load.}
\label{tab:cantilever}
\begin{tabular}{llcccc}
\toprule
Test & Mesh & \multicolumn{2}{c}{QS-C} & \multicolumn{2}{c}{QS-G}\\
 & & $-U$ & $W$ & $-U$ & $W$\\
\midrule
End shear, $P=4$ & $16\times1$ & 3.2930 & 6.7047 & 3.2930 & 6.7047\\
 & $32\times2$ & 3.2905 & 6.7013 & 3.2905 & 6.7013\\
 & $64\times4$ & 3.2899 & 6.7004 & 3.2899 & 6.7004\\
 & elastica & \multicolumn{2}{c}{3.2894 \quad 6.6996} & \multicolumn{2}{c}{}\\
\midrule
Roll-up, $M=2\pi M_0$ & $16\times1$ & 11.671 & 0.029 & 11.671 & 0.029\\
 & $32\times2$ & 11.916 & 0.002 & 11.916 & 0.002\\
 & exact & \multicolumn{2}{c}{12.000 \quad 0.000} & \multicolumn{2}{c}{}\\
\bottomrule
\end{tabular}
\end{table}

\subsection{Slit annular plate}
\begin{figure}[t]
\centering
\includegraphics[width=0.48\textwidth]{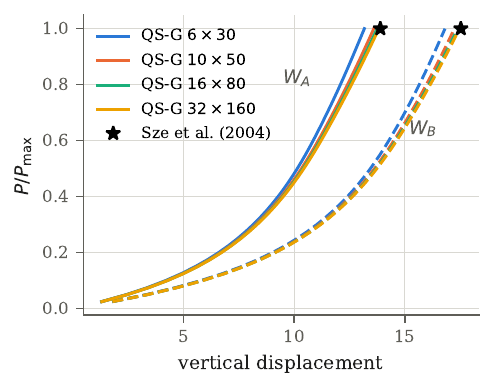}\hfill
\includegraphics[width=0.42\textwidth]{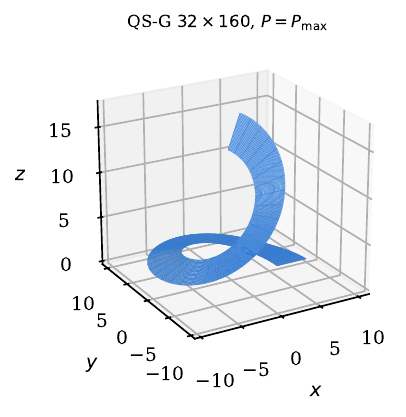}
\caption{Slit annular plate. Left: load--displacement curves at points $A$ (solid) and $B$ (dashed) for QS-G on four meshes, with the reference values at $P_{\max}$. Right: deformed configuration at $P_{\max}$.}
\label{fig:slit}
\end{figure}

The slit annular plate \cite{Sze2004} ($R_i=6$, $R_o=10$, $t=0.03$, $E=21\times10^6$, $\nu=0$) is clamped along one side of the slit and loaded on the other side by a dead vertical line force of $0.8$ per unit length ($P_{\max}=3.2$), applied in 40 increments. It undergoes a large twisting deformation into a helicoid-like shape (\cref{fig:slit}). The vertical displacements of the inner ($A$) and outer ($B$) corners of the loaded edge are listed in \cref{tab:slit}. Both variants converge monotonically from below. Richardson extrapolation from the three finest meshes gives $W_A,W_B=$ 13.854 and 17.492 (observed orders 1.84 and 1.84)for QS-G and 13.856 and 17.493for QS-C. The two variants agree to $0.02\,\%$, and the extrapolated values lie within $0.3\,\%$ of the reference values $13.891$ and $17.528$ of Sze et al., which were themselves computed numerically. On the standard $6\times30$ mesh QS-G is within $5.2\,\%$ ($W_A$) and $4.1\,\%$ ($W_B$) of the reference. QS-C is stiffer on coarse meshes, in line with the linear results.

\begin{table}[t]
\centering\small
\caption{Slit annular plate: vertical displacements at points $A$ and $B$ at $P_{\max}=3.2$.}
\label{tab:slit}
\begin{tabular}{lcccc}
\toprule
Mesh & \multicolumn{2}{c}{QS-C} & \multicolumn{2}{c}{QS-G}\\
 & $W_A$ & $W_B$ & $W_A$ & $W_B$\\
\midrule
$6\times30$ & 12.012 & 15.648 & 13.168 & 16.813\\
$10\times50$ & 13.113 & 16.757 & 13.595 & 17.236\\
$16\times80$ & 13.538 & 17.179 & 13.746 & 17.385\\
$24\times120$ & 13.703 & 17.343 & 13.803 & 17.441\\
$32\times160$ & 13.765 & 17.404 & 13.824 & 17.462\\
Richardson ($h\to0$) & 13.856 & 17.493 & 13.854 & 17.492\\
Sze et al.\ \cite{Sze2004} & \multicolumn{2}{c}{13.891 \quad 17.528} & & \\
\bottomrule
\end{tabular}
\end{table}

\subsection{Linearised buckling of an axially compressed cylinder}
\label{sec:buckling}
A complete cylinder ($R=1$, $L=1$, $t=0.01$, $E=1$, $\nu=0$; Batdorf parameter $Z=L^2/(Rt)=100$) is meshed with $n_\theta\times n_y$ elements over the full circumference. At both ends the radial and circumferential displacements vanish. The lower end is also fixed axially; the upper end carries a uniform axial line load. The directors are free. With $\nu=0$ the prebuckling state is exactly membrane, with no boundary layer, so the classical critical line load $N_{\mathrm{cl}}=Et^2/(R\sqrt{3(1-\nu^2)})$ \cite{TimoshenkoGere1961} is the natural reference. The linearised buckling problem
\begin{equation}
\bm{K}_0\bm\phi=\lambda\,\big(-\bm{K}'[\Delta\bm{q}_1]\big)\bm\phi,
\end{equation}
where $\Delta\bm q_1$ is the linear response to $N_{\mathrm{cl}}$, is solved with a shift-and-invert Lanczos method. The geometric stiffness $\bm K'[\Delta\bm q_1]$ is the exact forward-mode derivative of the AD tangent, so no separate geometric-stiffness matrix had to be derived or implemented.

\begin{figure}[t]
\centering
\includegraphics[width=0.85\textwidth]{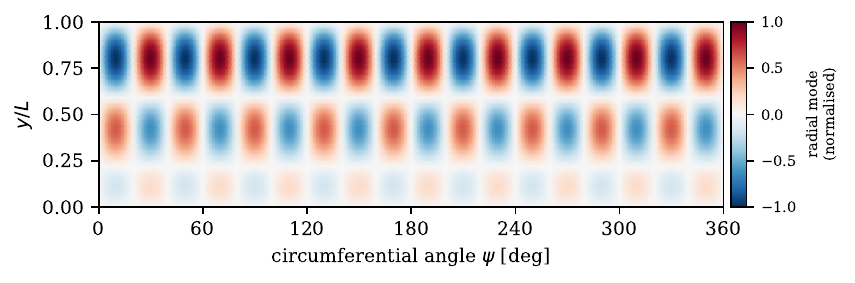}
\caption{Critical buckling mode of the axially compressed cylinder (QS-G, $192\times32$, $\lambda=1.002$): radial mode displacement over the unrolled surface.}
\label{fig:buckling}
\end{figure}

\Cref{tab:buckling} lists the lowest eigenvalue $\lambda=N_{\mathrm{cr}}/N_{\mathrm{cl}}$. The eigenvalues appear in pairs, as expected for the rotationally symmetric problem, and the meshes resolve the classical axisymmetric half-wavelength $\pi\sqrt{Rt}/(12(1-\nu^2))^{1/4}=0.169$ with 3 to 11 elements. Both variants converge monotonically from above to $\lambda\approx0.986$ on the finest mesh ($124\,800$ degrees of freedom), within $1.5\,\%$ of the classical value. A deviation of this size is expected. The classical formula is a Donnell-type, shear-rigid result, whereas the present model includes transverse shear flexibility, which alone lowers the critical load of the axisymmetric mode by approximately $\pi^2Et^2/(12k_sG\ell^2)\approx0.7\,\%$ for $\ell=0.169$, as well as non-shallow terms of order $t/R=1\,\%$. The critical mode (\cref{fig:buckling}) has nine full circumferential waves and three axial half-waves, with the largest amplitude near the loaded end.

\begin{table}[t]
\centering\small
\caption{Axially compressed cylinder: lowest buckling load factor $N_{\mathrm{cr}}/N_{\mathrm{cl}}$.}
\label{tab:buckling}
\begin{tabular}{lrcc}
\toprule
Mesh ($n_\theta\times n_y$) & dof & QS-C & QS-G\\
\midrule
$96\times16$ & 8160 & 1.0456 & 1.0639\\
$144\times24$ & 18000 & 1.0108 & 1.0178\\
$192\times32$ & 31680 & 0.9986 & 1.0021\\
$288\times48$ & 70560 & 0.9897 & 0.9908\\
$384\times64$ & 124800 & 0.9864 & 0.9867\\
\bottomrule
\end{tabular}
\end{table}

\section{Shear-deformable shells, dynamics and contact}
\label{sec:shearcontact}
\label{sec:kirchhoff}
The transverse shear degree of freedom is what distinguishes the present model from the Kirchhoff--Love shells that dominate visual computing \cite{Grinspun2003,Chen2018,Ni2024}. Its effect is negligible for thin isotropic shells but decisive for thick or transversely soft ones, such as sandwich and soft-core panels, laminates with compliant interlayers, layered materials like stacks of paper, and foams. Since IPC contact and implicit time integration are formulated as incremental potentials, the scalar shell energy enters them directly. This section first states the Kirchhoff--Love limit and the dynamic and contact layer, verifies the latter against exact solutions, and then quantifies the effect of transverse shear against an exact solution and in a contact problem.

\subsection{Kirchhoff--Love limit}
The transverse shear modulus $G_t$ in \cref{eq:W} is kept separate from the in-plane modulus $G$ to admit transversely isotropic, e.g.\ layered or soft-core, shells. The Kirchhoff--Love limit is obtained for $G_t\to\infty$. Because the edge-tied shear is free of shear locking (\cref{sec:locking}), the limit can be taken numerically; we use $G_t=10^4G$ (dynamic problems) or $10^6G$ (static problems). The edge shear constraint then becomes the discrete Kirchhoff condition $\gamma_{ij}=0$ of \cref{eq:edgeshear} along every edge, in the spirit of discrete Kirchhoff elements \cite{BatozTahar1982}.

\subsection{Implicit dynamics with contact and friction}
\label{sec:dynamics}
For dynamic problems we use backward Euler in its variational (incremental potential) form, which is standard for contact-rich simulation in visual computing \cite{Li2020IPC}. With time step $h$, lumped vertex masses $m_I=\rho\,t\,A_I$, rotary inertias $J_I=\rho\,t^3A_I/12$ of the directors, and the predictors $\hat\bx_I=\bx_I^n+h\bm v_I^n$ and $\hat\bd_I=\exp_{\bd_I^n}(h\,\dot\bd_I^n)$, the configuration at $t^{n+1}$ minimises
\begin{equation}
\begin{split}
\mathcal E(\bm q)={}&\sum_I\frac{m_I}{2h^2}\|\bx_I-\hat\bx_I\|^2+\sum_I\frac{J_I}{2h^2}\|\bd_I-\hat\bd_I\|^2\\
&+\Pi_h(\bm q)-\sum_I m_I\bm g\cdot\bx_I+B(\bm q)+F(\bm q),
\end{split}
\label{eq:incpot}
\end{equation}
where $\Pi_h$ is the discrete shell energy, $B$ the contact barrier and $F$ the friction potential. The director inertia term follows from the kinetic energy $\tfrac12\int\rho\,\zeta^2\|\dot\bd\|^2\dd\zeta=\tfrac{\rho t^3}{24}\|\dot\bd\|^2$ per unit area. Contact follows Incremental Potential Contact (IPC) \cite{Li2020IPC} with the thickness offset of codimensional IPC \cite{Li2021CIPC}. For every contact pair $k$ with unsigned distance $d_k$ and offset $\xi_k$, we use
\begin{equation}
B=\kappa\sum_k w_k\,b(d_k-\xi_k),\qquad b(s)=\begin{cases}-(s-\hat d)^2\ln(s/\hat d), & 0<s<\hat d,\\ 0, & s\ge\hat d,\end{cases}
\end{equation}
with area weights $w_k$. The offsets are $\xi=t/2$ for shell--obstacle pairs and $\xi=t$ for self-contact, so the barrier acts on the shell surfaces $\bx\pm\tfrac t2\bd$ rather than on the mid-surface. Self-contact is resolved by point--triangle and edge--edge pairs on a contact proxy, together with the edge--edge mollifier of \cite{Li2020IPC}. For quadrilateral meshes the proxy splits each face into two triangles with a checkerboard diagonal pattern, which preserves the symmetry group of structured meshes. For triangle meshes the proxy is the mesh itself. Shell--obstacle contact uses vertex distances to analytic signed distance functions (plane, sphere, cylinder, rounded box). Pairs whose distance in the reference configuration is below $2(\xi+\hat d)$ are excluded. Friction uses the lagged smoothed Coulomb potential of IPC,
\begin{equation}
F=\sum_k\mu_k\lambda_k^n\,f_0\big(\|\bm T_k^{n\top}\Delta\bm u_k\|\big),\quad f_0(y)=\begin{cases}-\frac{y^3}{3\epsilon_v^2h^2}+\frac{y^2}{\epsilon_vh}+\frac{\epsilon_vh}{3}, & y<\epsilon_vh,\\[0.5ex] y,& y\ge\epsilon_vh,\end{cases}
\end{equation}
where $\lambda_k^n=-\kappa w_k b'(d_k^n-\xi_k)$ is the normal force, $\bm T_k^n$ the tangent basis and $\Delta\bm u_k$ the relative displacement of the closest points, all evaluated at the beginning of the step.

Each step is solved by Newton's method on \cref{eq:incpot}. We use the exact Hessian of the shell energy and fall back to a per-element positive semidefinite projection only when the exact Newton direction is not a descent direction. This choice resulted from a test during the preparation of this study: in a $20\times20$ version of the drape of \cref{sec:drape}, projecting always reduced Newton's method to linear convergence (contraction about $0.77$ per iteration) once the sheet wrinkled. Contact and friction Hessians are always projected. Every Newton step is filtered by additive continuous collision detection (ACCD) \cite{Li2021CIPC} over the swept candidate set, followed by backtracking on $\mathcal E$, so all iterates are intersection-free by construction. The iteration stops when the Newton direction satisfies $\|\Delta\bx\|_\infty/h<\varepsilon_N$ \cite{Li2020IPC}, with $\varepsilon_N=10^{-4}$\,m/s in the application examples and $10^{-6}$\,m/s in the friction verification. If a step does not converge within 30 iterations, it is restored and repeated as two half steps (recursively). Quasi-static problems with contact are solved with the same machinery without the inertia terms.

\subsection{Verification of the dynamic and contact layer}
\label{sec:dynverif}
The dynamic layer is verified by two problems with exact references. First, the lowest bending frequency of a cantilevered strip ($L=1$, $b=0.1$, $t=0.01$, $E=10^7$, $\nu=0$, $\rho=1000$ in SI units) is computed from $\bm K_0\bm\phi=\omega^2\bm M\bm\phi$ with the lumped mass and rotary inertia of \cref{sec:dynamics}. It converges to the Euler--Bernoulli value $f_{\mathrm{EB}}=1.8751^2/(2\pi L^2)\sqrt{EI/\rho A}$ (\cref{tab:dynfreq}). The remaining deviation of $1.1\times10^{-4}$ on the finest mesh is of the order $(t/L)^2=10^{-4}$ of the rotary-inertia and shear corrections that the Euler--Bernoulli value neglects.

Second, a $0.2\times0.2$ sheet ($t=1$\,mm, $\rho=1000$) is placed on a plane inclined at $\vartheta$ and released under gravity with Coulomb friction coefficient $\mu$ ($\hat d=1$\,mm, $\xi=0.5$\,mm, $\epsilon_v=10^{-4}$\,m/s, $h=2$\,ms). For $\tan\vartheta<\mu$ the sheet must stick; otherwise it must slide with $a=g(\sin\vartheta-\mu\cos\vartheta)$. The computed accelerations, fitted over $t\in[0.1,0.3]$\,s, agree with the exact values to four significant digits (\cref{tab:dynincline}). In the sticking case the residual creep velocity ($4.7\times10^{-5}$\,m/s) stays below the friction smoothing velocity $\epsilon_v$, as the smoothed Coulomb law implies. In all runs the minimum gap stays positive and close to the equilibrium value of the barrier.

\begin{table}[t]
\centering\small
\begin{minipage}{0.36\textwidth}\centering
\caption{First bending frequency of a cantilevered strip (QS-G).}
\label{tab:dynfreq}
\begin{adjustbox}{max width=\textwidth}\begin{tabular}{lcc}
\toprule
Mesh & $f_1$ & $f_1/f_{\mathrm{EB}}$\\
\midrule
$10\times1$ & 0.16110 & 0.99728\\
$20\times2$ & 0.16142 & 0.99927\\
$40\times4$ & 0.16150 & 0.99977\\
$80\times8$ & 0.16152 & 0.99989\\
\bottomrule
\end{tabular}\end{adjustbox}
\end{minipage}\hfill
\begin{minipage}{0.6\textwidth}\centering
\caption{Sheet on an inclined plane with friction: computed and exact accelerations.}
\label{tab:dynincline}
\begin{adjustbox}{max width=\textwidth}\begin{tabular}{cccccc}
\toprule
$\vartheta$ & $\mu$ & regime & $|a|$ computed [m/s$^2$] & $g(\sin\vartheta-\mu\cos\vartheta)_+$ & min.\ gap [mm]\\
\midrule
\SI{20}{\degree} & 0.5 & stick & 0.0000 & 0.0000 & 0.547\\
\SI{35}{\degree} & 0.5 & slip & 1.6090 & 1.6088 & 0.571\\
\SI{35}{\degree} & 0.2 & slip & 4.0197 & 4.0196 & 0.571\\
\SI{35}{\degree} & 0.0 & slip & 5.6268 & 5.6268 & 0.571\\
\bottomrule
\end{tabular}\end{adjustbox}
\end{minipage}
\end{table}

\subsection{Cylindrical bending with variable transverse shear modulus}
\begin{figure}[t]
\centering
\includegraphics[width=0.55\textwidth]{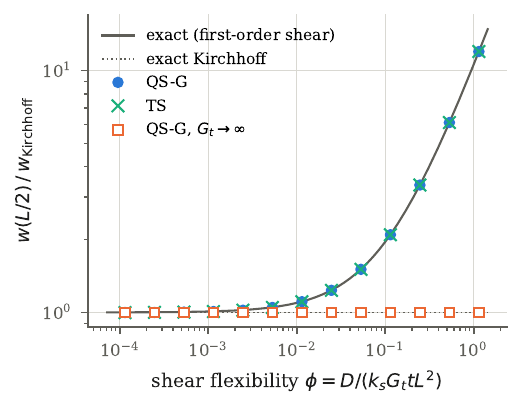}
\caption{Cylindrical bending of a simply supported strip: midspan deflection normalised by the Kirchhoff value versus the shear flexibility parameter $\phi$ ($32\times2$ elements).}
\label{fig:shearstrip}
\end{figure}

A simply supported strip ($L=1$, $t=0.02$, $E=1$, $\nu=0.3$) under uniform load $q$ is analysed in cylindrical bending (plane strain, symmetry conditions on the lateral edges) with transverse shear moduli $G_t/G$ from $1$ to $10^{-4}$. The exact first-order shear deformation midspan deflection is
\begin{equation}
w=\frac{5qL^4}{384D}+\frac{qL^2}{8k_sG_tt}=w_{\mathrm K}\,(1+9.6\,\phi),\qquad \phi=\frac{D}{k_sG_ttL^2},
\end{equation}
with $w_{\mathrm K}$ the Kirchhoff value. \Cref{fig:shearstrip} shows that QS-G and the Cosserat triangle TS (\cref{sec:baselines}) follow the exact curve over the whole range, from the Kirchhoff limit to a deflection 12.0\unskip~times larger. The same element with $G_t\to\infty$ reproduces $w_{\mathrm K}$, so it is a Kirchhoff--Love element. \Cref{tab:shearconv} shows second-order convergence for all values of $G_t$, with no locking in either limit.

\begin{table}[t]
\centering\small
\caption{Cylindrical bending: computed midspan deflection divided by the exact first-order shear value.}
\label{tab:shearconv}
\begin{tabular}{rccc ccc}
\toprule
 & \multicolumn{3}{c}{QS-G} & \multicolumn{3}{c}{TS}\\
$n_x$ & $G_t/G=1$ & $10^{-2}$ & $10^{-4}$ & $1$ & $10^{-2}$ & $10^{-4}$\\
\midrule
4 & 0.90011 & 0.90989 & 0.99165 & 0.90012 & 0.91008 & 0.99168\\
8 & 0.97503 & 0.97747 & 0.99791 & 0.97504 & 0.97759 & 0.99793\\
16 & 0.99376 & 0.99437 & 0.99948 & 0.99377 & 0.99442 & 0.99948\\
32 & 0.99844 & 0.99859 & 0.99987 & 0.99845 & 0.99861 & 0.99987\\
64 & 0.99961 & 0.99965 & 0.99997 & 0.99961 & 0.99965 & 0.99997\\
\bottomrule
\end{tabular}
\end{table}

\subsection{A shear-soft slab over a table edge}
\begin{figure}[t]
\centering
\includegraphics[width=0.85\textwidth]{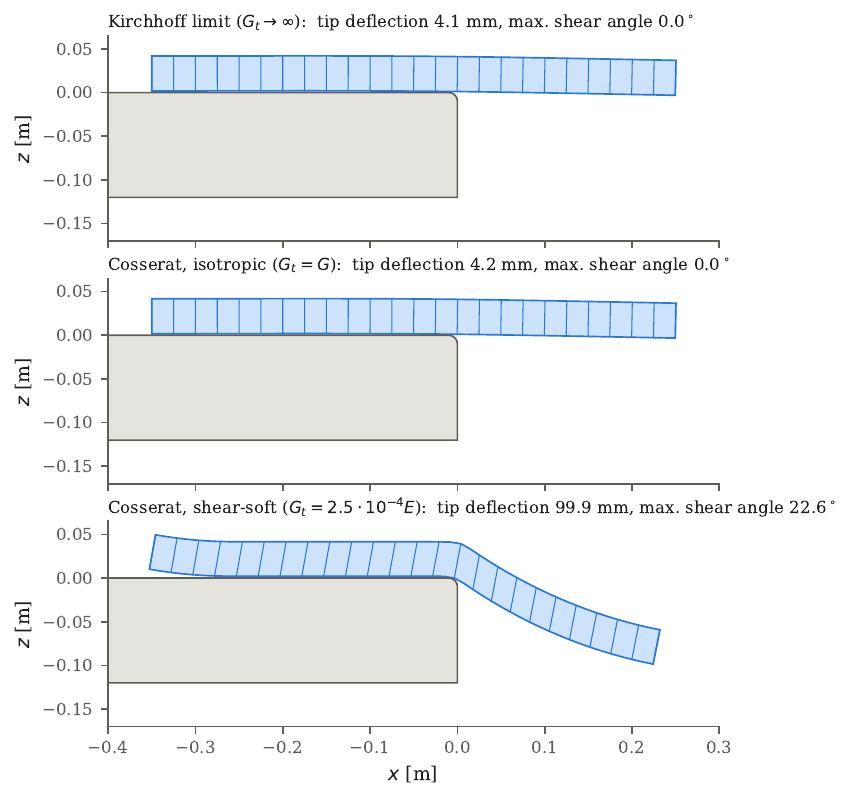}
\caption{Thick slab over a table edge at rest (section $y=0$). The shaded band is the shell volume $\bx\pm\tfrac t2\bd$; lines are the directors.}
\label{fig:ream}
\end{figure}

A slab of length $0.6$\,m, width $0.2$\,m and thickness $t=0.04$\,m ($E=20$\,MPa, $\nu=0.3$, $\rho=800$\,kg/m$^3$) rests on a table with a rounded edge (radius $0.01$\,m) and overhangs it by $0.25$\,m. It is released under gravity with friction ($\mu=0.5$) and IPC contact with offset $\xi=t/2$. A mass-proportional damping of $10\,\mathrm s^{-1}$ lets it reach its rest state within $2$\,s ($48\times8$ QS-G elements, $h=5$\,ms). Three materials are compared: the Kirchhoff limit, the isotropic Cosserat shell ($G_t=G$), and a shear-soft Cosserat shell with $G_t=2.5\times10^{-4}E$, which is representative of a ream of paper or a soft-core board (\cref{fig:ream,tab:ream}). For the isotropic material the Cosserat result differs from the Kirchhoff limit by $0.1$\,mm, i.e.\ the model reduces to Kirchhoff--Love where it should. The shear-soft slab drapes over the edge with a tip deflection of $0.1$\,m and shear angles up to \SI{23}{\degree}. Its directors stay close to vertical while the mid-surface turns, the familiar ``sliding pages'' of a bent book. A Kirchhoff--Love model cannot represent this kinematics at any stiffness.

\begin{table}[t]
\centering\small
\caption{Slab over a table edge: rest state.}
\label{tab:ream}
\begin{adjustbox}{max width=\textwidth}\begin{tabular}{lcccc}
\toprule
Variant & $G_t$ [Pa] & tip deflection [mm] & max.\ shear angle & mean Newton its/step\\
\midrule
Kirchhoff limit ($G_t\to\infty$) & $7.7\mathrm{e}{10}$ & 4.1 & \SI{0.0}{\degree} & 1.4\\
Cosserat, isotropic ($G_t=G$) & $7.7\mathrm{e}{6}$ & 4.2 & \SI{0.0}{\degree} & 1.4\\
Cosserat, shear-soft ($G_t=2.5\cdot10^{-4}E$) & $5.0\mathrm{e}{3}$ & 99.9 & \SI{22.6}{\degree} & 2.3\\
\bottomrule
\end{tabular}\end{adjustbox}
\end{table}

\section{Quadrilaterals and triangles on identical vertex sets}
\label{sec:quadtri}
A triangle-based analysis of a quadrilateral net has to choose one of two diagonals in every face. This section asks whether the choice matters and how the quadrilateral formulation compares with triangles on the same vertex sets. The triangulations are \emph{right} and \emph{left} (all diagonals in one direction) and \emph{alt} (checkerboard, which restores the symmetry group of a structured grid).

\subsection{Triangle baselines}
\label{sec:baselines}
\Cref{tab:baselines} defines the two triangle discretisations, which are implemented in the same code and use the same material law, loads and solvers.
\begin{table}[t]
\centering\small
\caption{Triangle discretisations used for comparison. Only TS is a reference for consistent triangle elements; DS is the standard bending model of visual computing and is included as a baseline for that community.}
\label{tab:baselines}
\begin{adjustbox}{max width=\textwidth}
\begin{tabular}{p{0.07\textwidth}p{0.36\textwidth}p{0.25\textwidth}p{0.25\textwidth}}
\toprule
 & Definition & Rank and patch tests (distorted patch) & Role in this paper\\
\midrule
TS & Cosserat P1 triangle: linear positions and directors, constant membrane and bending strains, transverse shear tied at the three edge midpoints as in \cref{eq:edgeshear} and reconstructed in the rotated RT$_0$ space, i.e.\ MITC3 shear \cite{LeeBathe2004} for the geometrically exact director model & rank correct; membrane and bending patch tests passed to machine precision & reference for a consistent triangle; all claims about triangles refer to TS\\
DS & discrete shells \cite{Grinspun2003}: SVK constant-strain membrane, hinge energy $k_b\sum_e 3\|\bar\be\|^2/\bar A_e\,(\theta_e-\bar\theta_e)^2$, positions only; $k_b=D/6$, the value for which the hinge energy of a cylinder is exact on equilateral meshes (calibrated numerically; $k_b=D/3$ gives $2.0027$ times the exact energy at $h=1/80$ and $1/160$) & rank correct; membrane test passed; bending test failed by 20\,\%\unskip & graphics baseline only; results do not transfer to triangle elements in general\\
\bottomrule
\end{tabular}
\end{adjustbox}
\end{table}
The hinge energy is a discrete mean-curvature model whose accuracy depends on the mesh \cite{Wardetzky2007}. Higher-order or improved triangles, e.g.\ MITC3+ \cite{LeeLeeBathe2014}, are not considered; the conclusions below are therefore stated for TS and DS only.

\subsection{Isotropy: cylindrical bending at an arbitrary angle}
\label{sec:isotropy}
A flat square plate ($L=1$, $t=0.01$, $\nu=0.3$) is bent into a cylinder of radius $R=2L/\pi$ (a \SI{90}{\degree} wrap) whose axis makes the angle $\alpha$ with the mesh lines. Pure cylindrical bending is an exact, load-free equilibrium of the model: the moments are constant, and membrane forces and shear vanish. The exact positions and directors are prescribed on the boundary (for DS, which has no directors, on the two outermost vertex rings), and the interior is solved. Because the continuous problem is isotropic, a consistent discretisation must converge to the exact energy $E_{\mathrm{ex}}=\tfrac12D\kappa^2L^2$ for every $\alpha$.

\begin{figure}[t]
\centering
\includegraphics[width=\textwidth]{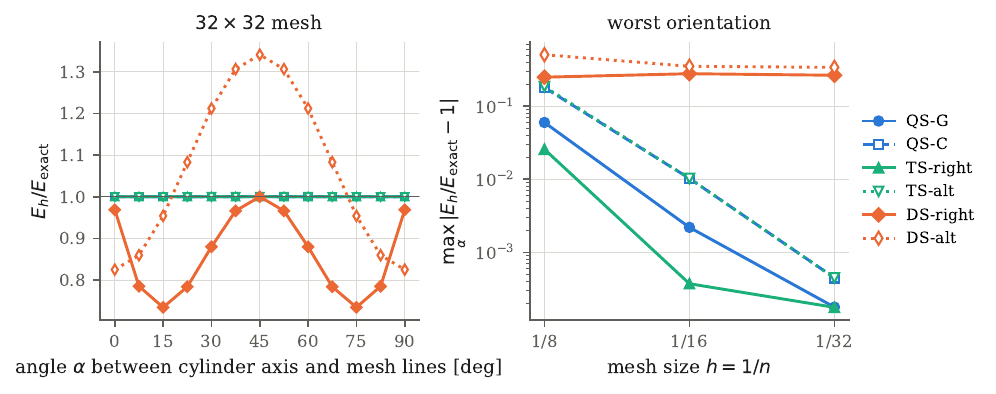}
\caption{Isotropy test. Left: discrete energy of cylindrical bending normalised by the exact energy, versus the angle between the cylinder axis and the mesh lines ($32\times32$). Right: worst case over all angles versus mesh size.}
\label{fig:isotropy}
\end{figure}

\Cref{fig:isotropy,tab:isotropy} show that QS-G, QS-C and TS do so. Their energy errors depend on $\alpha$ on coarse meshes, as any discretisation's do, but the worst case over all angles drops by more than a factor of four per refinement and is at most $4.5\mathrm{e}{-4}$\unskip~on the $32\times32$ mesh. Discrete shells converge in position, because the boundary rings prescribe the geometry, but their energy does not converge to the exact value. It approaches a limit that depends on the orientation and on the triangulation: between 0.73 and 1.00 (uniform diagonals) and between 0.83 and 1.34 (checkerboard) of the exact value over the range of $\alpha$. With the calibration $k_b=D/6$ the hinge energy is exact on equilateral meshes. On the right-triangle meshes obtained by splitting quadrilaterals it is not, and no single constant could make it exact for all orientations. This is the diagonal bias of hinge energies in its cleanest form: an effective bending stiffness that depends on the direction of bending relative to the triangulation.

\begin{table}[t]
\centering\small
\caption{Isotropy test: $E_h/E_{\mathrm{ex}}$ for three orientations and the worst case over 13 orientations $\alpha\in[0^\circ,90^\circ]$.}
\label{tab:isotropy}
\begin{tabular}{llcccc}
\toprule
Variant & $n$ & $\alpha=0^\circ$ & $22.5^\circ$ & $45^\circ$ & $\max_\alpha|E_h/E-1|$\\
\midrule
QS-G & 8 & 1.0174 & 1.0447 & 1.0600 & 0.0600\\
 & 16 & 1.0002 & 1.0016 & 1.0022 & 0.0022\\
 & 32 & 0.9998 & 0.9999 & 0.9998 & 0.0002\\
\midrule
QS-C & 8 & 1.0223 & 1.0717 & 1.1804 & 0.1804\\
 & 16 & 1.0003 & 1.0034 & 1.0103 & 0.0103\\
 & 32 & 0.9998 & 1.0000 & 1.0004 & 0.0004\\
\midrule
TS-right & 8 & 1.0256 & 1.0161 & 1.0039 & 0.0257\\
 & 16 & 1.0003 & 1.0001 & 0.9998 & 0.0004\\
 & 32 & 0.9998 & 0.9998 & 0.9999 & 0.0002\\
\midrule
TS-alt & 8 & 1.0254 & 1.0760 & 1.1853 & 0.1853\\
 & 16 & 1.0003 & 1.0035 & 1.0103 & 0.0103\\
 & 32 & 0.9998 & 1.0000 & 1.0004 & 0.0004\\
\midrule
DS-right & 8 & 0.9454 & 0.8040 & 1.0163 & 0.2500\\
 & 16 & 0.9402 & 0.7764 & 1.0006 & 0.2789\\
 & 32 & 0.9689 & 0.7838 & 1.0000 & 0.2655\\
\midrule
DS-alt & 8 & 0.8753 & 1.1652 & 1.5075 & 0.5075\\
 & 16 & 0.8189 & 1.0839 & 1.3522 & 0.3522\\
 & 32 & 0.8250 & 1.0828 & 1.3407 & 0.3407\\
\bottomrule
\end{tabular}
\end{table}

\subsection{A planar-quad freeform roof}
\label{sec:roof}
\begin{figure}[t]
\centering
\includegraphics[width=\textwidth]{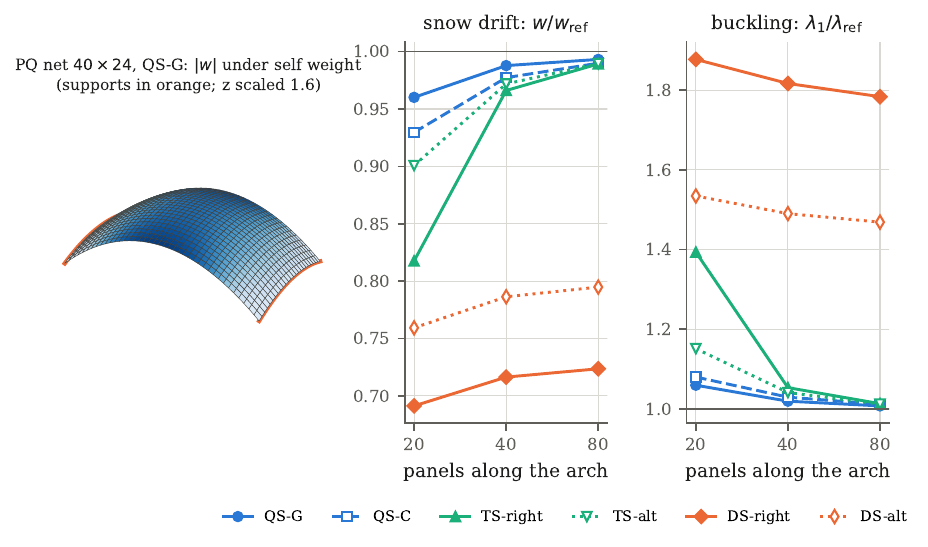}
\caption{PQ freeform roof. Left: the $40\times24$ PQ net, coloured by the vertical deflection under self-weight. Middle and right: maximum deflection under the snow drift and lowest buckling factor, normalised by the extrapolated reference, versus the number of panels along the arch.}
\label{fig:roof}
\end{figure}

Planar-quad (PQ) meshes are the basis of glass and steel panelisation in freeform architecture \cite{Pottmann2007,Liu2006}. A translational surface $\bX(u,v)=(u,\,v,\,f(u)+g(v))$ sampled along its generators is a PQ net for any choice of profiles. We take a concrete roof of $20\times12$\,m with an arch of rise $2.5$\,m along $u$ and a transverse sag of $0.6$\,m along $v$ ($t=0.1$\,m, $E=30$\,GPa, $\nu=0.2$). It is pinned along the two arch ends, the long edges are free, and the loads are self-weight ($2.5$\,kN/m$^2$) plus a snow drift of $1.0$\,kN/m$^2$ on one quadrant (\cref{fig:roof}). The PQ net with $1$\,m panels ($20\times12$) is the analysis mesh. The triangle variants use the same vertices with one of the three diagonal patterns. We compare the maximum vertical deflection under the drift load and the linear buckling factor $\lambda_1$ for self-weight plus drift, the latter with the AD geometric stiffness (\cref{sec:ad}), against references from Richardson extrapolation of QS-G on $40\times24$, $80\times48$ and $160\times96$ meshes: $w_{\mathrm{ref}}=4.039$\,mm and $\lambda_{\mathrm{ref}}=13.473$ (observed orders 0.84 and 1.35)\unskip.

\Cref{tab:roof,fig:roof} show the following.
\begin{itemize}
\item \textbf{Panel-scale accuracy (QS versus TS).} On the architectural mesh QS-G is within $4\,\%$ of the reference deflection and $6\,\%$ of the buckling factor. TS on uniform diagonals is $18\,\%$ too stiff and overestimates $\lambda_1$ by up to $39\,\%$, which is unconservative; the checkerboard pattern reduces this to $15\,\%$. Under refinement TS converges to the same values as the quadrilaterals.
\item \textbf{Diagonal choice (TS).} Under symmetric self-weight the exact solution is symmetric about both mid-planes. The quadrilateral solutions are symmetric to round-off. TS on uniform diagonals breaks the symmetry by $0.5\,\%$ of the peak deflection at $40\times24$, and switching from right to left diagonals changes $\lambda_1$ by up to $0.026\,\lambda_{\mathrm{ref}}$.
\item \textbf{Graphics baseline (DS).} DS converges neither in deflection ($0.69\to0.72$ of the reference) nor in buckling ($1.88\to1.78$) and still overestimates $\lambda_1$ by $47$--$78\,\%$ on the finest mesh, consistent with its failed bending patch test. This concerns the hinge model, not triangle elements in general.
\end{itemize}

\begin{table}[t]
\centering\small
\caption{PQ roof: normalised drift deflection and buckling factor, and symmetry defect $\max|w(\bx)-w(\bx')|/\max|w|$ under symmetric load ($\bx'$ the mirror point).}
\label{tab:roof}
\begin{adjustbox}{max width=\textwidth}\begin{tabular}{lccccccc}
\toprule
 & \multicolumn{3}{c}{$w_{\mathrm{drift}}/w_{\mathrm{ref}}$} & \multicolumn{3}{c}{$\lambda_1/\lambda_{\mathrm{ref}}$} & sym.\ defect\\
Variant & $20\times12$ & $40\times24$ & $80\times48$ & $20\times12$ & $40\times24$ & $80\times48$ & ($40\times24$)\\
\midrule
QS-G & 0.960 & 0.988 & 0.993 & 1.060 & 1.020 & 1.008 & $<10^{-10}$\\
QS-C & 0.930 & 0.977 & 0.990 & 1.080 & 1.030 & 1.012 & $<10^{-10}$\\
TS-right & 0.818 & 0.966 & 0.989 & 1.393 & 1.053 & 1.013 & $5.0\mathrm{e}{-3}$\\
TS-left & 0.820 & 0.966 & 0.989 & 1.367 & 1.050 & 1.013 & $5.0\mathrm{e}{-3}$\\
TS-alt & 0.901 & 0.972 & 0.990 & 1.151 & 1.041 & 1.012 & $<10^{-10}$\\
DS-right & 0.691 & 0.716 & 0.724 & 1.877 & 1.817 & 1.783 & $4.0\mathrm{e}{-2}$\\
DS-left & 0.696 & 0.719 & 0.725 & 1.767 & 1.718 & 1.688 & $4.0\mathrm{e}{-2}$\\
DS-alt & 0.759 & 0.786 & 0.795 & 1.534 & 1.490 & 1.469 & $<10^{-10}$\\
\bottomrule
\end{tabular}\end{adjustbox}
\end{table}

\subsection{Directional bias in a symmetric drape}
\label{sec:drape}
A square sheet ($1\times1$\,m, $t=2$\,mm, $E=5$\,MPa, $\nu=0.3$, $\rho=1000$\,kg/m$^3$) is released just above a sphere of radius $0.25$\,m and drapes over it under gravity (implicit Euler, $h=10$\,ms, $2$\,s; IPC contact with the sphere and with itself, $\hat d=2$\,mm; friction $\mu=0.4$ with the sphere and $0.2$ in self-contact; dynamics and contact as in \cref{sec:shearcontact}). The problem and the quadrilateral mesh are invariant under the symmetry group $D_4$ of the square. A triangulation with uniform diagonals is invariant only under the reflections in the two diagonals and the rotation by \SI{180}{\degree}; the checkerboard triangulation is again $D_4$-invariant. We monitor the defect of the four-fold symmetry, $\max_I\|\bm R_{90}\bx_I-\bx_{\sigma(I)}\|/L$ with $\sigma$ the rotated vertex partner, and the difference $\Delta z$ between the mean corner heights on the two diagonals.

\begin{figure}[t]
\centering
\includegraphics[width=\textwidth]{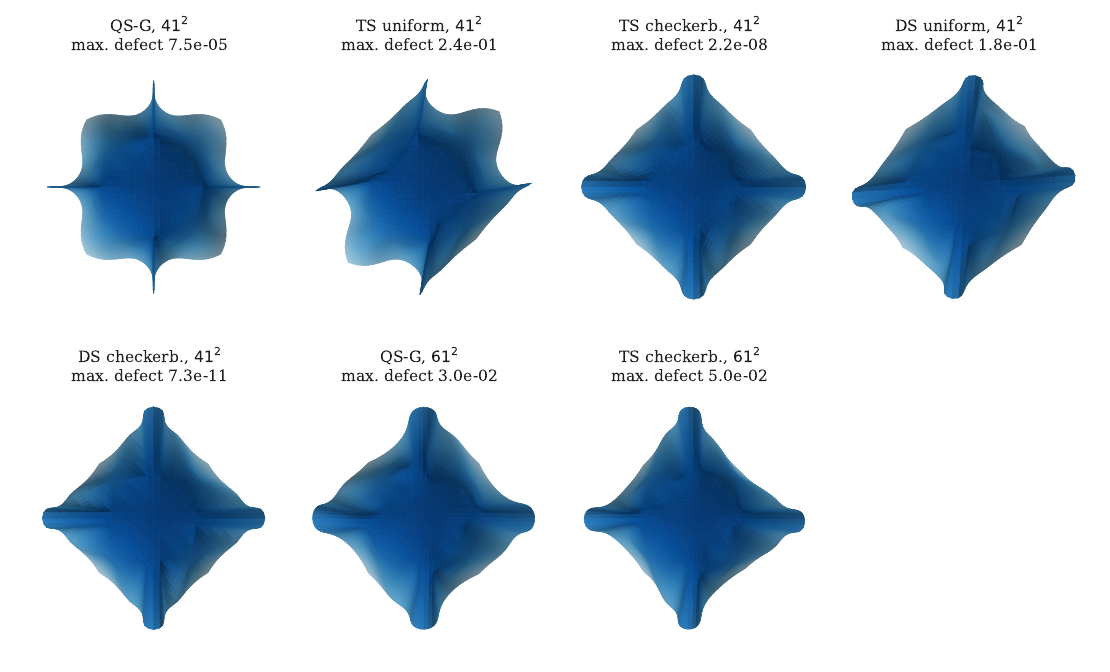}
\caption{Drape of a square sheet over a sphere at $t=2$\,s, top view coloured by height. On a given mesh all variants use the same vertices, material, contact and friction. The value given is the maximum over time of the four-fold symmetry defect.}
\label{fig:drape}
\end{figure}

\Cref{tab:drape,fig:drape} isolate one effect. On uniform triangulations the mesh breaks the symmetry from the first contact on, for both triangle models: the defect is $3$--$7\times10^{-4}$ after $0.05$\,s and $0.12$--$0.15$ after $0.25$\,s, the sheet folds along the mesh diagonal, and $\Delta z$ reaches $4.9$\,cm (TS) and $8.8$\,cm (DS). On $D_4$-invariant meshes, quadrilateral or checkerboard, the defect stays at or below $2\times10^{-6}$ up to $0.25$\,s. On the finer $61\times61$ meshes both the quadrilateral and the checkerboard-triangle drape lose the symmetry later in the motion (defect $0.03$--$0.05$, $\Delta z\le0.6$\,cm), which we interpret as a physical bifurcation once the folds are resolved. The fold patterns on the $41\times41$ meshes are not converged. On the $61\times61$ meshes QS-G and checkerboard TS agree in the fold pattern and, to within $3$\,cm, in the corner positions. The quadrilateral advantage in this example is therefore the absence of a mesh-imposed direction, not a better fold pattern; a consistent triangle on a symmetric triangulation achieves the same. Systematic comparisons for cloth-like problems, including anisotropic textiles and runtime, are left to future work.

\begin{table}[t]
\centering\small
\caption{Drape: four-fold symmetry defect at two early times and maximum over $2$\,s, maximum difference of the mean corner heights on the two diagonals, and mean Newton iterations per step.}
\label{tab:drape}
\begin{adjustbox}{max width=\textwidth}\begin{tabular}{llccccc}
\toprule
Variant & mesh & \multicolumn{3}{c}{symmetry defect} & max.\ $|\Delta z|$ & Newton its\\
 & & $t=0.05$\,s & $t=0.25$\,s & max over $2$\,s & [cm] & per step\\
\midrule
QS-G & $41^2$ & $<10^{-14}$ & $2.1\mathrm{e}{-10}$ & $7.5\mathrm{e}{-5}$ & 0.00 & 5.7\\
TS uniform & $41^2$ & $3.1\mathrm{e}{-4}$ & $1.2\mathrm{e}{-1}$ & $2.4\mathrm{e}{-1}$ & 4.90 & 5.8\\
TS checkerboard & $41^2$ & $<10^{-14}$ & $1.5\mathrm{e}{-9}$ & $2.2\mathrm{e}{-8}$ & 0.00 & 4.8\\
DS uniform & $41^2$ & $7.3\mathrm{e}{-4}$ & $1.5\mathrm{e}{-1}$ & $1.8\mathrm{e}{-1}$ & 8.80 & 7.4\\
DS checkerboard & $41^2$ & $<10^{-14}$ & $1.5\mathrm{e}{-13}$ & $7.3\mathrm{e}{-11}$ & 0.00 & 5.9\\
QS-G & $61^2$ & $4.8\mathrm{e}{-11}$ & $3.1\mathrm{e}{-10}$ & $3.0\mathrm{e}{-2}$ & 0.59 & 6.2\\
TS checkerboard & $61^2$ & $1.5\mathrm{e}{-13}$ & $2.0\mathrm{e}{-6}$ & $5.0\mathrm{e}{-2}$ & 0.13 & 5.5\\
\bottomrule
\end{tabular}\end{adjustbox}
\end{table}

\subsection{Summary of the comparison}
\Cref{tab:quadtri_summary} collects the comparison. Against the consistent triangle TS, the quadrilateral advantages are accuracy at the panel scale on structured nets and independence of an arbitrary diagonal choice; both formulations converge to the same solutions. Against the graphics baseline DS, the differences are of a different kind, because DS does not converge to the shell energy on these meshes.

\begin{table}[t]
\centering\small
\caption{Summary of the comparison on identical vertex sets.}
\label{tab:quadtri_summary}
\begin{adjustbox}{max width=\textwidth}
\begin{tabular}{p{0.19\textwidth}p{0.25\textwidth}p{0.25\textwidth}p{0.25\textwidth}}
\toprule
Test & QS-G / QS-C & TS (consistent triangle) & DS (graphics baseline)\\
\midrule
isotropy, $32\times32$ & energy error $\le4.5\times10^{-4}$ for all angles & energy error $\le4.5\times10^{-4}$ for all angles & orientation-dependent limit, $0.73$--$1.34$ times the exact energy\\
PQ roof, panel mesh $20\times12$ & $w$: $-4\,\%$, $\lambda_1$: $+6\,\%$ (QS-G) & $w$: $-18\,\%$, $\lambda_1$: up to $+39\,\%$ (uniform) & $w$: $-31\,\%$, $\lambda_1$: $+88\,\%$; not convergent\\
PQ roof, symmetry & exact & uniform: broken ($0.5\,\%$); checkerboard: exact & uniform: broken ($4\,\%$); checkerboard: exact\\
drape, $41\times41$ & $D_4$ symmetry kept (defect $\le8\times10^{-5}$) & uniform: diagonal fold from first contact; checkerboard: symmetric & uniform: diagonal fold from first contact; checkerboard: symmetric\\
unknowns per vertex & 5 & 5 & 3\\
\bottomrule
\end{tabular}
\end{adjustbox}
\end{table}

\section{Discussion}
\label{sec:discussion}
\subsection{What the paper contributes}
The paper does not propose a new shell theory or a new element. It rewrites one specific discretisation, the geometrically exact, director-based MITC4 shell with an inextensible director, as a local vertex--edge energy: a sum of three-vertex corner stencils built from incident edges and director differences, plus transverse shear strains defined on edges (\cref{prop:equiv}). With vertex quadrature the rewriting is exact; the Gauss variant is the familiar element. The contribution lies in this energy representation and in what follows from it. All discrete quantities, residual, consistent tangent, geometric stiffness and the input of the incremental potential for dynamics and contact, are derived from one scalar function, and are therefore mutually consistent by construction. The same representation states precisely which discrete-geometry energies on quadrilateral meshes are admissible: energies built from edge and diagonal lengths, which are the natural transfer of triangle-based discrete shells, fail the patch test (\cref{rem:ed}).

Because the discretisation coincides with MITC4, its approximation properties are inherited and need not be re-derived. The benchmarks (\cref{sec:bench}) and the mesh-quality study (\cref{sec:meshquality}) confirm this rather than establish it: QS-G behaves like MITC4 on the obstacle course, and the reduced director accuracy on randomly distorted meshes is the one expected from the approximation theory of the MITC shear space \cite{ABF2005}.

\subsection{What the representation enables, and at what cost}
\Cref{tab:benefitcost} weighs the practical consequences of the representation, namely automatic differentiation, systematic verification by manufactured solutions, local operator evaluation and the use of one energy for dynamics and contact, against their measured costs and the extent of the evidence.

\begin{table}[!htb]
\centering\small
\caption{Benefits and costs of the vertex--edge energy representation, and the extent of the evidence in this paper.}
\label{tab:benefitcost}
\begin{adjustbox}{max width=\textwidth}
\begin{tabular}{p{0.13\textwidth}p{0.28\textwidth}p{0.29\textwidth}p{0.26\textwidth}}
\toprule
Capability & Benefit & Cost & Extent of the evidence\\
\midrule
automatic differentiation & residual, consistent tangent and geometric stiffness from one face energy, without hand derivation; three Newton iterations per increment in all MMS convergence runs; exact $\bm K'$ for buckling & residual $1.5$, tangent about $25$ energy evaluations; tangent temporaries of about $60$\,kB per face unless batched; compilation about $10$\,s per mesh; with a direct solver the factorisation dominates beyond a few thousand dofs & phase-by-phase timings and memory up to $3.3\times10^5$ dofs on one CPU; no hand-coded reference in the same framework; no GPU\\
MMS verification & every term of the nonlinear model tested, including Neumann data; exposed unstable manufactured states, blindness of Dirichlet-only tests to locking and an unsafe stopping criterion at $L/t=10^4$ & stability rules (R1)--(R3) and an eigenvalue check per problem; the director tension changes error constants, so magnitudes from different $\mu$ are not comparable & five manufactured problems, rotations up to \SI{90}{\degree}; regular, smooth, random and unstructured meshes; observed rates, no a priori proof\\
local operator evaluation & Hessian--vector products face by face with $O(N)$ memory, verified to round-off; the same kernels give the tangent by coloured products & one product costs $1.7$ residuals or $24$--$36$ CSR products; Jacobi-type preconditioners need $h^{-1}$-growing iteration counts & linear Scordelis--Lo up to $8.3\times10^4$ dofs and one nonlinear case; the robust (AMG) preconditioner is built from an assembled matrix\\
one energy for dynamics and contact & the shell energy enters the IPC incremental potential directly; one element covers shear-soft shells and the Kirchhoff--Love limit & implicit Euler is dissipative; contact acts on an offset piecewise-linear proxy & frequency and friction tests to four digits; exact first-order shear solution; one contact example with transverse shear\\
\bottomrule
\end{tabular}
\end{adjustbox}
\end{table}

Three points deserve emphasis. First, AD is not free. Its main computational cost is the face Hessian, and its main memory cost the scratch space of the vectorised Hessian kernel, which batching bounds. For direct solvers these costs are dominated by the factorisation once the mesh is moderately large, so the practical gain of AD is the removal of derivations and of inconsistencies between residual and tangent, not speed. Second, the verification was useful precisely because it failed in instructive ways during the preparation of this study. The failures were not caused by the discretisation but by unstable manufactured states, by Dirichlet-only boundary data that hide locking, and by a stopping criterion that is unsafe for extremely thin shells. Third, the matrix-free evaluation is shown as a working operator, not as a competitive solver. Its cost per product exceeds that of a sparse matrix--vector product by more than an order of magnitude on a CPU, and it pays off only together with a preconditioner that is robust in the thickness; in our prototype that preconditioner still requires one assembled matrix.

\subsection{Limitations and range of validity}
\Cref{tab:limits} collects the limitations. Three of them bound the claims of this paper most directly.
\begin{itemize}
\item \textbf{Mesh dependence.} Optimal rates were observed on regular and smoothly distorted meshes; on unstructured meshes with extraordinary vertices the position rates were optimal and the director rates between $1.67$ and $1.96$ on the finest levels. On meshes that remain non-parallelogram under refinement the director rates drop to $0.67$--$0.84$, a property of the MITC shear space that the present element shares with MITC4. QS-C additionally shows membrane locking on coarse curved meshes, and the triangle comparison depends on the diagonal pattern of the triangulation.
\item \textbf{Matrix-free solution.} The demonstration covers one benchmark family on one CPU. Robust, fully matrix-free preconditioning for thin shells, GPU execution and a comparison with dedicated matrix-free implementations \cite{KronbichlerKormann2012,Pundir2026} are open.
\item \textbf{Range of the verification and contact examples.} The verification establishes that the discrete equations are solved correctly for the five manufactured problems and the benchmarks shown; the large Green strains of the manufactured states test the equations, not the validity of the SVK law (\cref{tab:validity}). The contact examples verify the dynamic and frictional layer against exact solutions and illustrate the effect of transverse shear; contact between thick shells at sharp folds is approximate, and the backward Euler scheme is dissipative.
\end{itemize}

\begin{table}[!htb]
\centering\small
\caption{Limitations and open points.}
\label{tab:limits}
\begin{adjustbox}{max width=\textwidth}
\begin{tabular}{p{0.2\textwidth}p{0.48\textwidth}p{0.25\textwidth}}
\toprule
Topic & Limitation & Possible remedy\\
\midrule
material & SVK plane stress, adequate for small strains only; large MMS strains test the equations, not the law & hyperelastic laws chosen for the applications\\
mesh quality & director convergence reduced on non-parallelogram meshes (MITC shear space) & smooth or subdivided meshes (\cref{tab:meshrec}); improved shear spaces\\
membrane locking & QS-C on coarse curved meshes & QS-G; remedies of \cite{KoLeeBathe2017,NeunteufelSchoeberl2021}\\
AD cost & tangent about $25$ energy evaluations, large temporaries without batching; no comparison with hand-coded elements & batching; hand-coded reference\\
matrix-free & robust preconditioning for thin shells still requires assembled information; CPU only & matrix-free multigrid; GPU implementations\\
sensitivities & element level only; no adjoint or implicit differentiation of complete simulations & follow-up work\\
time integration & backward Euler, dissipative; mass damping used in one example & energy-conserving or stiffly accurate schemes \cite{GebhardtRolfes2017,Michels2017}\\
contact & barrier acts on a piecewise-linear proxy of the offset mid-surface; approximate for thick shells at sharp folds & thickness-aware contact geometry\\
triangles & comparison limited to TS and DS; no higher-order or improved triangles & e.g.\ MITC3+ \cite{LeeLeeBathe2014}\\
\bottomrule
\end{tabular}
\end{adjustbox}
\end{table}

\section{Conclusions}
\label{sec:conclusion}
We have rewritten the geometrically exact, director-based MITC4 shell as a local vertex--edge energy and examined what this representation makes possible and at what cost. The main conclusions are the following.
\begin{enumerate}
\item The vertex--edge energy equals bilinear director interpolation with vertex quadrature and MITC4 shear tying; its Gauss variant is the director-based MITC4 element, and edge-and-diagonal length energies are not consistent on general quadrilaterals.
\item Residual, consistent tangent and geometric stiffness follow from one face energy by automatic differentiation. The residual costs about $1.5$ and the face tangent about $25$ energy evaluations; with a direct solver the factorisation dominates beyond a few thousand degrees of freedom. The benefit of AD is consistency without hand derivation, not speed.
\item With AD-generated loads and boundary data and with stable manufactured states, manufactured solutions verify every term of the nonlinear model. In the cases studied, the observed rates are optimal on regular and smoothly distorted meshes; on unstructured meshes the position rates are optimal and the director rates approach the optimal value under refinement, and no shear locking occurs for $L/t$ from $10$ to $10^4$. The director tension $\mu$ governs the stability of manufactured states; positive definiteness has to be checked for every new problem.
\item Face-wise Hessian--vector products give a verified matrix-free tangent operator at $1.7$ residual evaluations per product. It becomes competitive with a sparse direct solver only with a thickness-robust preconditioner, which in the present prototype is built from one assembled matrix.
\item The same energy drives implicit dynamics with incremental potential contact and friction and spans shear-soft shells and the Kirchhoff--Love limit. On identical vertex sets, a consistent Cosserat triangle converges to the same solutions but is stiffer at the panel scale and depends on the choice of diagonals.
\end{enumerate}

\paragraph{Outlook}
Two directions follow directly. First, simulation-level sensitivities by implicit differentiation and adjoints, for form finding, thickness optimisation and parameter identification on quadrilateral meshes from architectural geometry. Second, matrix-free multigrid preconditioning for thin shells and larger contact-rich applications, together with systematic comparisons against suitable triangle methods in accuracy, mesh-direction dependence, runtime and memory.
\FloatBarrier

\section*{Code and data availability}
The implementation (JAX/Python), all input scripts and the raw result files from which every table and figure in this paper is generated will be openly available after publication.

\section*{Declaration of competing interest}
The authors declare that they have no known competing financial interests or personal relationships that could have appeared to influence the work reported in this paper.

\section*{CRediT authorship contribution statement}
\textbf{Michael A. Kraus:} Conceptualization, Methodology, Software, Validation, Formal analysis, Investigation, Visualization, Writing -- original draft, Writing -- review \& editing.

\textbf{Dominik Schillinger:} Conceptualization, Methodology, Validation, Writing -- review \& editing.

\textbf{Dominik L. Michels:} Conceptualization, Methodology, Validation, Writing -- review \& editing.

\section*{Declaration of generative AI and AI-assisted technologies in the manuscript preparation process}
During the preparation of this work, the authors used generative AI tools, specifically Claude Opus 5.5 (Anthropic) and GPT-6.2-Astra (OpenAI), to support code implementation, numerical experimentation, and text formulation and refinement. All AI-assisted outputs were carefully reviewed and edited by the authors, who take full responsibility for the content of the published article.

\section*{Acknowledgements}
The authors gratefully acknowledge funding from TU Darmstadt as well as Claude API credits provided to researchers at research institutions working on high-impact scientific projects.

\appendix
\section{Manufactured fields}
\label{app:fields}
\setcounter{table}{0}
All problems use $E=1$, $\nu=0.3$, $k_s=5/6$, the dilation parameter $\beta=0.15$ (except MMS-3) and the director tension $\mu=k_sGt$ (except MMS-3). The fields are written for the homotopy parameter $\lambda\in[0,1]$. The director is $\bd^\ast=\mathcal{R}(\bm\omega^\ast)\bD$ with Rodrigues' rotation $\mathcal R(\bm\omega)\bm v=\cos\|\bm\omega\|\bm v+\tfrac{\sin\|\bm\omega\|}{\|\bm\omega\|}\bm\omega\times\bm v+\tfrac{1-\cos\|\bm\omega\|}{\|\bm\omega\|^2}(\bm\omega\cdot\bm v)\bm\omega$, and $\bD$ is the unit normal of $\bX$. We write $(x,y)=(s^1,s^2)$.

\paragraph{MMS-1} $\Omega=(0,1)^2$, $t=0.05$, $\bX=(x,y,0)$,
\begin{align*}
\bm u^\ast&=\lambda\big[\beta\bX+(0.02\sin\pi x\,y,\ 0.015\,x\sin\pi y,\ 0.25\sin\pi x\sin\pi y+0.1xy)\big],\\
\bm\omega^\ast&=0.75\lambda\,(0.3x\sin\pi y+0.4\sin\pi y,\ -0.25y\sin\pi x-0.4\sin\pi x,\ 0.1xy).
\end{align*}

\paragraph{MMS-2} $\Omega=(-0.6,0.6)\times(0,1.2)$, $t=0.02$, $\bX=(\sin x,\,y,\,\cos x)$,
\begin{align*}
\bm u^\ast&=\lambda\big[\beta\bX+(0.03\sin\pi y\cos x,\ 0.02xy,\ -0.3\sin\pi y\cos1.2x-0.1x^2)\big],\\
\bm\omega^\ast&=\lambda\,(0.6\cos\pi y\cos x,\ 0.5\sin1.5x\sin\pi y,\ 0.2y).
\end{align*}

\paragraph{MMS-3} $\Omega=(0,1)^2$, $t\in\{10^{-1},\dots,10^{-4}\}$, $\bX=(x,y,0)$, $\vartheta=\lambda\tfrac\pi2x^2$,
\begin{equation*}
\bphi^\ast=\Big(\int_0^x\cos\vartheta(\tau)\dd\tau,\ y,\ \int_0^x\sin\vartheta(\tau)\dd\tau\Big),\qquad \bd^\ast=(-\sin\vartheta,0,\cos\vartheta).
\end{equation*}
In the locking study the edge $x=0$ is clamped (exact positions and directors). On the other three edges the exact tractions $\nu_\alpha\bm P^\alpha$ and boundary director loads $\nu_\alpha\bm Q^\alpha$ are applied; they are generated by AD in the same way as the body loads, with $\bm\nu$ the outward unit normal in the parameter plane.

\paragraph{MMS-4} $\Omega=(-\tfrac12,\tfrac12)^2$, $t=0.02$, $\bX=(x,y,xy)$,
\begin{align*}
\bm u^\ast&=\lambda\big[\beta\bX+(0.02\sin\pi y\,x,\ -0.02\cos\pi x\,y,\ 0.3\cos\pi x\cos\pi y)\big],\\
\bm\omega^\ast&=\lambda\,(0.5\sin\pi(y+\tfrac12),\ -0.4\cos\pi x\sin\pi y+0.3x,\ 0.2xy).
\end{align*}
The randomly distorted meshes perturb each interior vertex by $0.2h\,\xi$ with $\xi$ uniformly distributed in $[-1,1]^2$. The smoothly distorted meshes use the map $(x,y)\mapsto(x+0.08L\sin2\pi\hat x\sin2\pi\hat y,\ y+0.08L\sin\pi\hat x\cos\pi\hat x\sin2\pi\hat y)$ with normalised coordinates $\hat x,\hat y\in[0,1]$.

\paragraph{MMS-5} $\Omega=(-0.6,0.6)^2$, $t=0.01$, $\bX=\bm p/\|\bm p\|$ with $\bm p=(x,y,1)$, $b=\exp(-4(x^2+y^2))$,
\begin{align*}
\bm u^\ast&=\lambda\big[\beta\bX+(0.03xb,\ 0.03yb+0.02xy,\ -0.45b)\big],\\
\bm\omega^\ast&=\lambda\,(3.2yb+0.2xy,\ -3.2xb,\ 0.1x).
\end{align*}

\section{Complete convergence tables}
\label{app:tables}
\setcounter{table}{0}
\begin{table}[h]
\centering\scriptsize
\caption{Relative errors and observed convergence rates for the manufactured problems on regular meshes.}
\label{tab:mmsrates}
\begin{adjustbox}{max width=\textwidth}\begin{tabular}{llrcccccc}
\toprule
Problem & Variant & $n$ & $e_{L^2}$ & rate & $e_{H^1}$ & rate & $e_{\bd}$ & rate\\
\midrule
MMS-1 & QS-C & 8 & $2.11\mathrm{e}{-2}$ & -- & $1.06\mathrm{e}{-1}$ & -- & $9.93\mathrm{e}{-3}$ & --\\
 &  & 16 & $5.33\mathrm{e}{-3}$ & 1.98 & $5.26\mathrm{e}{-2}$ & 1.01 & $2.53\mathrm{e}{-3}$ & 1.97\\
 &  & 32 & $1.34\mathrm{e}{-3}$ & 2.00 & $2.62\mathrm{e}{-2}$ & 1.00 & $6.34\mathrm{e}{-4}$ & 2.00\\
 &  & 64 & $3.35\mathrm{e}{-4}$ & 2.00 & $1.31\mathrm{e}{-2}$ & 1.00 & $1.58\mathrm{e}{-4}$ & 2.00\\
\cmidrule(lr){2-9}
 & QS-G & 8 & $8.38\mathrm{e}{-3}$ & -- & $1.05\mathrm{e}{-1}$ & -- & $1.03\mathrm{e}{-2}$ & --\\
 &  & 16 & $2.11\mathrm{e}{-3}$ & 1.99 & $5.24\mathrm{e}{-2}$ & 1.00 & $2.71\mathrm{e}{-3}$ & 1.93\\
 &  & 32 & $5.30\mathrm{e}{-4}$ & 2.00 & $2.62\mathrm{e}{-2}$ & 1.00 & $6.85\mathrm{e}{-4}$ & 1.98\\
 &  & 64 & $1.33\mathrm{e}{-4}$ & 2.00 & $1.31\mathrm{e}{-2}$ & 1.00 & $1.72\mathrm{e}{-4}$ & 2.00\\
\midrule
MMS-2 & QS-C & 8 & $1.92\mathrm{e}{-2}$ & -- & $1.35\mathrm{e}{-1}$ & -- & $2.64\mathrm{e}{-2}$ & --\\
 &  & 16 & $4.93\mathrm{e}{-3}$ & 1.96 & $6.76\mathrm{e}{-2}$ & 1.00 & $7.64\mathrm{e}{-3}$ & 1.79\\
 &  & 32 & $1.25\mathrm{e}{-3}$ & 1.98 & $3.38\mathrm{e}{-2}$ & 1.00 & $2.08\mathrm{e}{-3}$ & 1.88\\
 &  & 64 & $3.13\mathrm{e}{-4}$ & 1.99 & $1.69\mathrm{e}{-2}$ & 1.00 & $5.39\mathrm{e}{-4}$ & 1.95\\
\cmidrule(lr){2-9}
 & QS-G & 8 & $1.64\mathrm{e}{-2}$ & -- & $1.35\mathrm{e}{-1}$ & -- & $2.15\mathrm{e}{-2}$ & --\\
 &  & 16 & $4.15\mathrm{e}{-3}$ & 1.98 & $6.76\mathrm{e}{-2}$ & 1.00 & $5.91\mathrm{e}{-3}$ & 1.86\\
 &  & 32 & $1.04\mathrm{e}{-3}$ & 1.99 & $3.38\mathrm{e}{-2}$ & 1.00 & $1.58\mathrm{e}{-3}$ & 1.91\\
 &  & 64 & $2.62\mathrm{e}{-4}$ & 2.00 & $1.69\mathrm{e}{-2}$ & 1.00 & $4.06\mathrm{e}{-4}$ & 1.96\\
\midrule
MMS-4 & QS-C & 8 & $3.01\mathrm{e}{-2}$ & -- & $1.09\mathrm{e}{-1}$ & -- & $1.99\mathrm{e}{-2}$ & --\\
 &  & 16 & $7.64\mathrm{e}{-3}$ & 1.98 & $5.37\mathrm{e}{-2}$ & 1.02 & $5.65\mathrm{e}{-3}$ & 1.82\\
 &  & 32 & $1.92\mathrm{e}{-3}$ & 1.99 & $2.67\mathrm{e}{-2}$ & 1.01 & $1.48\mathrm{e}{-3}$ & 1.93\\
 &  & 64 & $4.80\mathrm{e}{-4}$ & 2.00 & $1.34\mathrm{e}{-2}$ & 1.00 & $3.76\mathrm{e}{-4}$ & 1.98\\
\cmidrule(lr){2-9}
 & QS-G & 8 & $1.16\mathrm{e}{-2}$ & -- & $1.07\mathrm{e}{-1}$ & -- & $1.52\mathrm{e}{-2}$ & --\\
 &  & 16 & $2.90\mathrm{e}{-3}$ & 2.00 & $5.34\mathrm{e}{-2}$ & 1.00 & $4.06\mathrm{e}{-3}$ & 1.91\\
 &  & 32 & $7.26\mathrm{e}{-4}$ & 2.00 & $2.67\mathrm{e}{-2}$ & 1.00 & $1.04\mathrm{e}{-3}$ & 1.97\\
 &  & 64 & $1.82\mathrm{e}{-4}$ & 2.00 & $1.34\mathrm{e}{-2}$ & 1.00 & $2.62\mathrm{e}{-4}$ & 1.99\\
\midrule
MMS-5 & QS-C & 8 & $3.94\mathrm{e}{-2}$ & -- & $1.33\mathrm{e}{-1}$ & -- & $5.02\mathrm{e}{-2}$ & --\\
 &  & 16 & $1.00\mathrm{e}{-2}$ & 1.98 & $6.62\mathrm{e}{-2}$ & 1.01 & $1.26\mathrm{e}{-2}$ & 1.99\\
 &  & 32 & $2.51\mathrm{e}{-3}$ & 1.99 & $3.30\mathrm{e}{-2}$ & 1.00 & $3.16\mathrm{e}{-3}$ & 2.00\\
 &  & 64 & $6.29\mathrm{e}{-4}$ & 2.00 & $1.65\mathrm{e}{-2}$ & 1.00 & $7.90\mathrm{e}{-4}$ & 2.00\\
\cmidrule(lr){2-9}
 & QS-G & 8 & $3.39\mathrm{e}{-2}$ & -- & $1.32\mathrm{e}{-1}$ & -- & $4.66\mathrm{e}{-2}$ & --\\
 &  & 16 & $8.55\mathrm{e}{-3}$ & 1.99 & $6.61\mathrm{e}{-2}$ & 1.00 & $1.16\mathrm{e}{-2}$ & 2.00\\
 &  & 32 & $2.14\mathrm{e}{-3}$ & 2.00 & $3.30\mathrm{e}{-2}$ & 1.00 & $2.91\mathrm{e}{-3}$ & 2.00\\
 &  & 64 & $5.37\mathrm{e}{-4}$ & 2.00 & $1.65\mathrm{e}{-2}$ & 1.00 & $7.28\mathrm{e}{-4}$ & 2.00\\
\bottomrule
\end{tabular}\end{adjustbox}
\end{table}

\begin{table}[h]
\centering\scriptsize
\caption{Manufactured problems on unstructured quadrilateral meshes with extraordinary vertices.}
\label{tab:unstructured}
\begin{tabular}{llrcccccc}
\toprule
Problem & Variant & quads & $e_{L^2}$ & rate & $e_{H^1}$ & rate & $e_{\bd}$ & rate\\
\midrule
MMS-1 & QS-C & 216 & $1.03\mathrm{e}{-2}$ & -- & $9.30\mathrm{e}{-2}$ & -- & $4.51\mathrm{e}{-2}$ & --\\
 &  & 864 & $2.85\mathrm{e}{-3}$ & 1.85 & $4.64\mathrm{e}{-2}$ & 1.00 & $1.54\mathrm{e}{-2}$ & 1.55\\
 &  & 3456 & $7.61\mathrm{e}{-4}$ & 1.90 & $2.31\mathrm{e}{-2}$ & 1.01 & $4.54\mathrm{e}{-3}$ & 1.76\\
 &  & 13824 & $1.95\mathrm{e}{-4}$ & 1.96 & $1.15\mathrm{e}{-2}$ & 1.01 & $1.22\mathrm{e}{-3}$ & 1.90\\
 & QS-G & 216 & $5.66\mathrm{e}{-3}$ & -- & $9.06\mathrm{e}{-2}$ & -- & $4.88\mathrm{e}{-2}$ & --\\
 &  & 864 & $1.51\mathrm{e}{-3}$ & 1.91 & $4.55\mathrm{e}{-2}$ & 0.99 & $1.50\mathrm{e}{-2}$ & 1.70\\
 &  & 3456 & $3.87\mathrm{e}{-4}$ & 1.96 & $2.29\mathrm{e}{-2}$ & 0.99 & $4.12\mathrm{e}{-3}$ & 1.86\\
 &  & 13824 & $9.74\mathrm{e}{-5}$ & 1.99 & $1.14\mathrm{e}{-2}$ & 1.00 & $1.06\mathrm{e}{-3}$ & 1.96\\
\midrule
MMS-5 & QS-C & 216 & $1.77\mathrm{e}{-2}$ & -- & $9.41\mathrm{e}{-2}$ & -- & $2.45\mathrm{e}{-2}$ & --\\
 &  & 864 & $4.65\mathrm{e}{-3}$ & 1.93 & $4.66\mathrm{e}{-2}$ & 1.01 & $8.10\mathrm{e}{-3}$ & 1.60\\
 &  & 3456 & $1.21\mathrm{e}{-3}$ & 1.95 & $2.33\mathrm{e}{-2}$ & 1.00 & $2.66\mathrm{e}{-3}$ & 1.60\\
 &  & 13824 & $3.06\mathrm{e}{-4}$ & 1.98 & $1.16\mathrm{e}{-2}$ & 1.00 & $8.22\mathrm{e}{-4}$ & 1.70\\
 & QS-G & 216 & $1.44\mathrm{e}{-2}$ & -- & $9.26\mathrm{e}{-2}$ & -- & $2.21\mathrm{e}{-2}$ & --\\
 &  & 864 & $3.62\mathrm{e}{-3}$ & 1.99 & $4.63\mathrm{e}{-2}$ & 1.00 & $7.19\mathrm{e}{-3}$ & 1.62\\
 &  & 3456 & $9.12\mathrm{e}{-4}$ & 1.99 & $2.32\mathrm{e}{-2}$ & 1.00 & $2.39\mathrm{e}{-3}$ & 1.59\\
 &  & 13824 & $2.29\mathrm{e}{-4}$ & 1.99 & $1.16\mathrm{e}{-2}$ & 1.00 & $7.53\mathrm{e}{-4}$ & 1.67\\
\midrule
MMS-4 & QS-C & 216 & $1.64\mathrm{e}{-2}$ & -- & $1.06\mathrm{e}{-1}$ & -- & $5.64\mathrm{e}{-2}$ & --\\
 &  & 864 & $4.45\mathrm{e}{-3}$ & 1.88 & $5.22\mathrm{e}{-2}$ & 1.02 & $2.06\mathrm{e}{-2}$ & 1.45\\
 &  & 3456 & $1.17\mathrm{e}{-3}$ & 1.92 & $2.59\mathrm{e}{-2}$ & 1.01 & $6.75\mathrm{e}{-3}$ & 1.61\\
 &  & 13824 & $2.99\mathrm{e}{-4}$ & 1.97 & $1.29\mathrm{e}{-2}$ & 1.01 & $2.01\mathrm{e}{-3}$ & 1.75\\
 & QS-G & 216 & $9.22\mathrm{e}{-3}$ & -- & $1.03\mathrm{e}{-1}$ & -- & $5.92\mathrm{e}{-2}$ & --\\
 &  & 864 & $2.41\mathrm{e}{-3}$ & 1.94 & $5.14\mathrm{e}{-2}$ & 1.00 & $2.04\mathrm{e}{-2}$ & 1.54\\
 &  & 3456 & $6.15\mathrm{e}{-4}$ & 1.97 & $2.57\mathrm{e}{-2}$ & 1.00 & $6.40\mathrm{e}{-3}$ & 1.67\\
 &  & 13824 & $1.55\mathrm{e}{-4}$ & 1.99 & $1.29\mathrm{e}{-2}$ & 1.00 & $1.81\mathrm{e}{-3}$ & 1.83\\
\bottomrule
\end{tabular}
\end{table}

\bibliographystyle{elsarticle-num}
\bibliography{refs}

\end{document}